\RequirePackage{iftex}
\ifpdf\else\ifXeTeX\else
  \PassOptionsToPackage{dvipdfmx}{graphicx}
  \PassOptionsToPackage{dvipdfmx}{xcolor}
  \PassOptionsToPackage{dvipdfmx}{hyperref}
\fi\fi
 \documentclass[final,3p,times]{elsarticle}

\usepackage{amssymb}
\usepackage{amsmath}

\usepackage{graphicx}
\usepackage{hyperref}
\usepackage{xcolor}
\usepackage{array}	
\newcommand{\mut}{\mathrm{mut}}
\usepackage{adjustbox}

\journal{Acta Astronautica}

\begin{document}

\begin{frontmatter}



\title{Lifetime Distributions in Galactic Civilization Networks:\\  A Hierarchy of Moments and Connectivity Thresholds}


\author[FRIS,TCU]{Kohji Tsumura\corref{cor1}} 
\cortext[cor1]{Corresponding author}
\ead{tsumura@astr.tohoku.ac.jp}

\affiliation[FRIS]{organization={Frontier Research Institute for Interdisciplinary Sciences, Tohoku University},
            addressline={6-3, Aramaki aza Aoba},
            city={Sendai},
            postcode={980-8578},
            state={Miyagi},
            country={Japan}}

\affiliation[TCU]{organization={Department of Natural Science, Faculty of Science and Engineering, Tokyo City University},
            addressline={1-28-1 Tamazutsumi},
            city={Setagaya},
            postcode={158-8557},
            state={Tokyo},
            country={Japan}}

\begin{abstract}
The Drake equation estimates the number of communicating civilizations in the Galaxy from the rate at which they arise and their mean communicative lifetime, the period during which each transmits and listens. We model civilizations appearing at random times and places in a flat Galactic disc, each with its own lifetime and detection range, and ask what the mean lifetime determines. At a fixed appearance rate, the mean lifetime fixes the expected number of active civilizations. In a uniform disc, the mean number of civilizations each hears over its lifetime and the mean number detectable at one epoch depend only on the appearance rate, mean lifetime, mean detection area and lifetime--area covariance. These parameters also set a reference upper limit on contactability for an ideal complete survey with no detections. Whether contacts link up into a large-scale network requires more information. We compare two simulated populations with the same discretized log-normal lifetime distribution (standard deviation equal to the mean) and the same mean detection area. With a common detection range, these quantities equal those of a single-lifetime population, and the relay frontier, where half of civilizations are reached by relayed messages, hardly moves. With range proportional to lifetime, the number detectable at one epoch rises 3.1-fold, the audibility threshold, at which pairs linked in either direction form a large-scale network, falls by about 80 per cent, and in a Galactic-disc model the relay frontier moves outward by about 4 kpc. The mean lifetime alone therefore cannot predict network connectivity.
\end{abstract}

\begin{graphicalabstract}
\includegraphics[width=\linewidth]{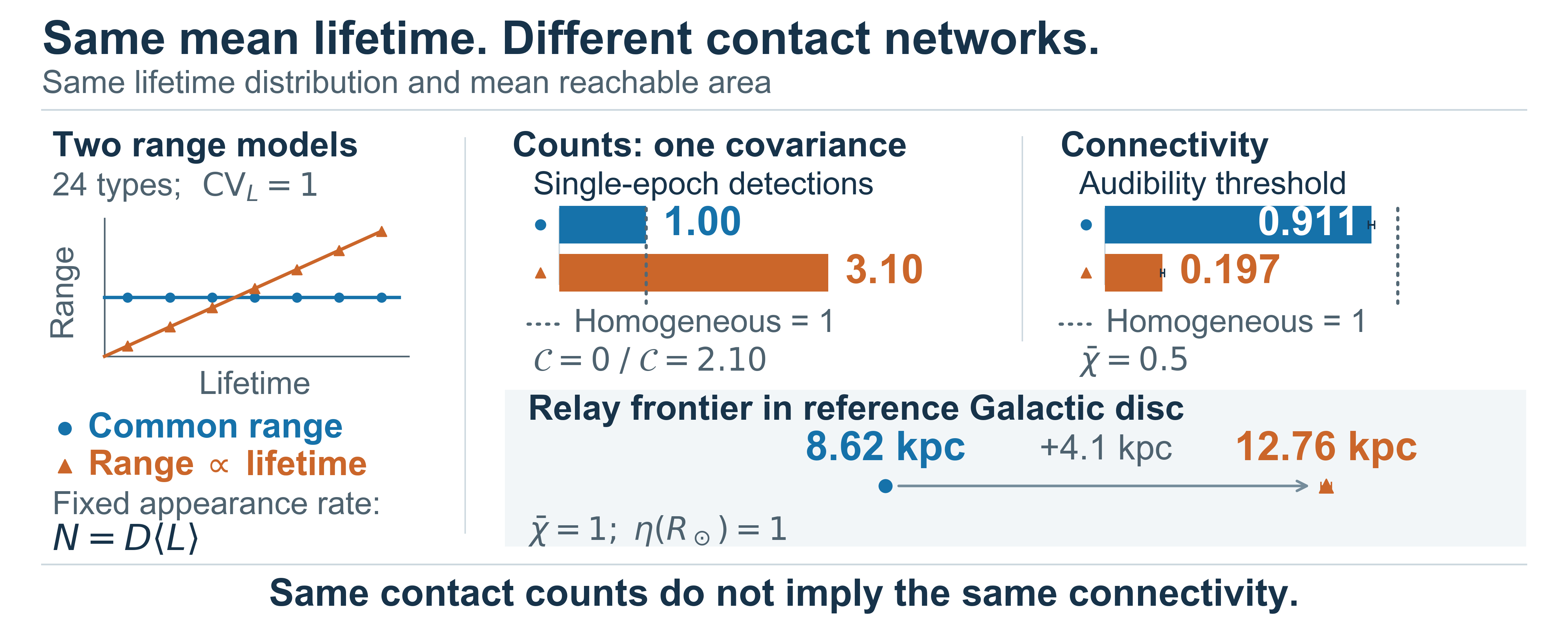}
\end{graphicalabstract}

\begin{highlights}
\item Mean lifetime fixes steady-state abundance at a given appearance rate
\item Listening and single-epoch counts depend on contactability and one covariance
\item Independent lifetimes and ranges give both counts their single-lifetime values
\item The correlated example has an audibility threshold 80\% below the homogeneous value
\item Long-lived civilizations dominate forwarding in the simulated relay trees
\end{highlights}


\end{frontmatter}



\section{Introduction}

The Drake equation expresses the number of communicating civilizations in the Galaxy as a product of seven factors \citep{Drake1965}.
Among them, the communicative lifetime $L$ is generally regarded as the dominant source of uncertainty.
In its steady-state form, the Drake equation uses the mean lifetime, $\langle L\rangle$, rather than the full lifetime distribution.
It gives $N = D\langle L\rangle$, where $N$ is the expected number of communicating civilizations present at an epoch
and $D$ is their appearance rate.
The abundance of civilizations therefore depends only on the first moment of the lifetime distribution.
At a common appearance rate, two populations with the same mean lifetime but radically different lifetime distributions have the same expected steady-state abundance.

Earlier probabilistic and dynamical treatments of the Drake equation addressed uncertainty in its factors and the temporal evolution of civilization abundance \citep{Maccone2010,Glade2012,Panov2017}.
\citet{Prantzos2020} emphasized the role of lifetime in abundance and Galactic occupation.
Here we ask what the mean lifetime tells us about communication: whether civilizations can hear one another, and whether those contacts form a network.
A related criticism was made by \citet{Cirkovic2004}, who argued that the Drake equation treats Galactic history too uniformly and ignores temporal structure.
That criticism concerns variation over cosmic time, whereas the present paper considers heterogeneity among civilizations in an otherwise stationary population.
This distinction matters because communication is a property of a pair of civilizations.
Finite signal lifetimes and light-travel delays affect detectability \citep{Smith2009,Grimaldi2017,Grimaldi2018,Balbi2018}.
In the present model, contact between two civilizations depends on both lifetimes, their ranges and the light-travel delay. Some contact quantities involve mixed or higher moments, while connectivity can require further information about the joint distribution.

Galactic Civilization Network Theory (GCNT) provides a framework for studying contact and connectivity.
Paper~I \citep{paper1} introduced the contactability $\eta=N(cL/R)^2$, the mean number of coexisting civilizations within communication range of a given civilization, where $c$ is the speed of light and $R$ the radius of the Galactic disc, and identified thresholds for contact and large-scale connectivity.
Paper~II \citep{paper2} extended the theory to a structured Galactic disc, in which contact and connectivity are lost across frontiers, bands of Galactocentric radius several kiloparsecs wide.
Paper~III \citep{paper3} reformulated the problem in spacetime, introduced the reach ratio $\chi=d_{\max}/cL$, with $d_{\max}$ the greatest distance at which a transmission can be detected,
and showed that contact separates into four networks: listening, in which one civilization receives the signal of another while the receiving civilization is active; audibility, in which at least one of a pair listens to the other; mutual listening, in which each listens to the other; and relay, in which a message is forwarded along a chain of listening links.
The numerical connectivity analyses of Papers~I--III used homogeneous populations, with a single lifetime and a single communication range. Paper~III also showed that the listening count, the mean number of civilizations that a civilization hears during its lifetime, is unchanged by a spread in lifetime at a common detection range.
The present paper replaces the pair $(L,d_{\max})$ by a joint distribution $P(L,d_{\max})$. At a common appearance rate, holding the mean lifetime fixed leaves the abundance predicted by the Drake equation unchanged. We measure how the distribution affects contact counts and connectivity.

The central question is therefore the following.
Which properties of contact and network connectivity are determined by the mean communicative lifetime, and which require more information about the distribution of lifetimes and ranges?

It is already known that long-lived civilizations are over-represented among detected civilizations.
\citet{Kipping2020} showed that, in an exponential-lifetime model, detection is biased towards older civilizations.
\citet{BalbiCirkovic2021} argued that the longevity of a technosignature, rather than the age of the civilization producing it, controls its detectability, and found that only the longest-lived technosignatures were likely to be detected in the populations they considered.
\citet{BalbiGrimaldi2024} showed that, for a stationary emission rate, the probability of detecting an emission is proportional to its longevity for any observational radius, whereas the longevity inferred from a detection depends on the form of the distribution.
For a stationary population with a distribution of signal lifetimes, \citet{Grimaldi2026} also derived contact counts over a finite observing interval.
These studies establish how lifetime affects detectability and contact counts.
The present paper instead separates the predictions that follow from the mean lifetime, those that also require one covariance between lifetime and reachable area, and those that require more of the distribution.
The first two groups are obtained from exact relations of a uniform planar model, and the third from numerical thresholds and Galactic-disc calculations.
We illustrate the distinction with two populations that have the same lifetime distribution and the same mean reachable area.

The paper is organized as follows. Section~\ref{sec:model} introduces the heterogeneous population model and the associated length-biased sampling.
Section~\ref{sec:ladder} derives the moment hierarchy and the exact contact-count relations, with the exponential benchmark treated in Section~\ref{sec:exponential}.
Section~\ref{sec:thresholds} presents the percolation thresholds,
and Section~\ref{sec:galaxy} applies the results to the structured Galactic disc of Papers~II and III.
Section~\ref{sec:discussion} brings these results together to answer the central question and discusses their implications for SETI.
Section~\ref{sec:conclusions} summarizes the results.
\ref{app:methods} describes the numerical methods.


\section{A population with a distribution of lifetimes}
\label{sec:model}

\subsection{The population}

We use the spacetime geometry of Paper~III.
Civilizations are points in the two-dimensional Galactic disc that appear as a Poisson process of intensity $\lambda$ per unit area per unit time.
Civilization $i$ appears at time $t_i$ and transmits and listens during the interval $[t_i,t_i+L_i]$, whose length $L_i$ is its communicative lifetime.
Its signals travel outward at the speed of light $c$ and can be detected out to a distance $d_i$, its detection range. Because the signals take time to travel, they can still be detected after the civilization has ceased to be active.
Contact between two civilizations therefore has a spatial condition, that their separation be within range, and a temporal condition, that a signal arrive while the receiving civilization is active (Section~\ref{sec:links}).
In the present paper each civilization draws its pair $(L_i,d_i)$ from a joint distribution $P(L,d_{\max})$.
The homogeneous lifetime and range assumptions of Papers~I--III correspond to the special case $P = \delta(L-L_0)\, \delta(d_{\max}-d_0)$, in which every civilization shares the same lifetime and range.

We use separate variables for lifetime and communication range because one does not determine the other, although they may be physically linked.
If the range of a civilization is set by its lifetime, then $d_{\max}=\chi cL$ with a common reach ratio $\chi$, and the two are perfectly correlated.
If range is set by instruments, $d_{\max}$ depends on technology.
Technology may improve while a civilization persists, but this does not by itself guarantee a positive correlation between total lifetime and range across civilizations.
Contact could also couple the two: in the non-linear model of \citet{Panov2017}, contacts extend both the communicative lifetime and the communication range of the civilizations involved.
The correlated population is therefore used below as a physically motivated comparison model, together with populations in which lifetime and range are independent.
The comparisons below examine both the spread in each quantity and the coupling between them.

\subsection{The active population and contactability}

A civilization with a longer communicative lifetime is more likely to be active at any given epoch.
The active population therefore follows the length-biased distribution
\begin{equation}
  P_{\rm act}(L, d_{\max}) \;=\; \frac{L\,P(L, d_{\max})}{\langle L\rangle},
  \label{eq:lengthbias}
\end{equation}
rather than $P$ itself.
This lifetime weighting is related to the first-contact selection effect discussed by \citet{Kipping2020}.
The surface density of coexisting civilizations remains $n=\lambda\langle L\rangle$, but the mean lifetime of the coexisting civilizations becomes
\begin{equation}
  \langle L\rangle_{\rm act}
  \;=\; \int L\,P_{\rm act}(L)\,\mathrm{d}L
  \;=\; \frac{\langle L^{2}\rangle}{\langle L\rangle}
  \;=\; \langle L\rangle\left(1 + \mathrm{CV}_L^{2}\right),
  \label{eq:Lact}
\end{equation}
where $P(L)$ and $P_{\rm act}(L)$ are the corresponding marginal lifetime distributions, and $\mathrm{CV}_L$ is the coefficient of variation of $P(L)$,
$\mathrm{CV}_L=\mathrm{SD}(L)/\langle L\rangle$ with $\mathrm{SD}(L)^{2}=\langle L^{2}\rangle-\langle L\rangle^{2}$.
Thus the mean lifetime of the active population already depends on the second moment of $P(L)$.

In the homogeneous models of Papers~I and III, the contactability is the mean number of coexisting civilizations within the common detection range of a given civilization.
For the present population, we define it using the average of $d_{\max}^{2}$ over civilization appearances,
\begin{equation}
  \eta \;\equiv\; \pi n \left\langle d_{\max}^{2}\right\rangle
     \;=\; \pi\lambda\left\langle L\right\rangle
           \left\langle d_{\max}^{2}\right\rangle ,
  \label{eq:eta}
\end{equation}
which reduces to $\eta=N(cL/R)^2$ when every civilization has $d_{\max}=cL$.
An average over the active population would instead weight each range by its lifetime.
The difference between the two averages is what makes the contact counts differ from $\eta$ in Section~\ref{sec:counts}.
At fixed mean range, a spread in range increases $\eta$ through $\langle d_{\max}^2\rangle$.
Unless another normalization is explicitly stated, population comparisons below hold $\langle L\rangle$ and $\langle d_{\max}^{2}\rangle$ fixed. We compare contact counts at the same $\eta$ and connectivity through the critical contactability $\eta_{\rm c}$, so that the comparison isolates structural effects.
The reach ratio $\chi=d_{\max}/cL$ of Paper~III compares the detection range with the distance light travels during the communicative lifetime.
We define its population counterpart, the population reach ratio, as
\begin{equation}
  \bar{\chi} \;\equiv\; \frac{\sqrt{\langle d_{\max}^{2}\rangle}}{c\,\langle L\rangle} .
  \label{eq:chibar}
\end{equation}

\subsection{Link conditions}
\label{sec:links}

\begin{figure*}
\centering
\includegraphics[width=\textwidth]{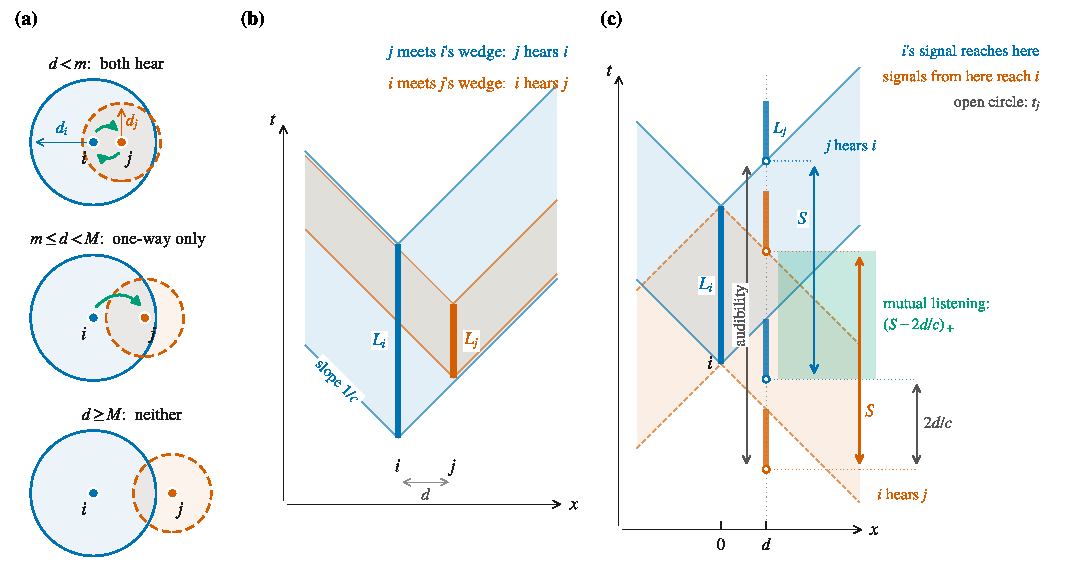}
\caption{Link conditions for civilizations with unequal lifetimes and ranges.
(a) Spatial structure as a function of separation $d$, with $i$ the farther-reaching civilization.
For $d<m=\min(d_i,d_j)$, each civilization lies within the detection range of the other, so listening is possible in both directions.
For $m\le d<M=\max(d_i,d_j)$ only $i$ can be heard by $j$, producing an annulus in which only one-way audibility is possible.
No link exists for $d\ge M$.
(b) The same pair in spacetime; panels (b) and (c) assume $d<m$, so both spatial range conditions are satisfied.
The worldlines have durations $L_i$ and $L_j$, and the shaded wedges show the spacetime regions reached by each transmission.
The pair shown is mutually listening.
(c) The worldline of $j$ shifted in time.
Each listening condition admits a window of width $S=L_i+L_j$.
The windows are offset by $2d/c$. Mutual listening corresponds to their overlap, with width $(S-2d/c)_+$. Audibility corresponds to their union, with total width $2S-(S-2d/c)_+$.
}
\label{fig:geometry}

\end{figure*}

The link conditions now depend on the lifetimes and ranges of both civilizations.
Let $\Delta t=t_j-t_i$ and let $d$ be their separation. Civilization $j$ hears civilization $i$ when
\begin{equation}
  \frac{d}{c}-L_j \;<\; \Delta t \;<\; \frac{d}{c}+L_i
  \ \ \text{and}\ \ d < d_i .
  \label{eq:window}
\end{equation}
The reverse condition follows by exchanging $i$ and $j$.
The temporal structure is the same as in Paper~III, with the window width $2L$ replaced by $S=L_i+L_j$.
Here $d_i$ is the distance at which the signal of civilization $i$ can be detected by a receiver of fixed reference sensitivity. This convention is natural for SETI: the reference sensitivity is included in $d_i$ and therefore in $\eta$ and $\chi$. Receiver-dependent ranges are treated in Section~\ref{sec:bothsides}.
The spatial structure is new.
Writing $m=\min(d_i,d_j)$ and $M=\max(d_i,d_j)$, the range condition is met in both directions for $d<m$ but only in one direction for $m\le d<M$.
Mutual listening therefore requires $d<m$, whereas audibility, in which at least one of the pair hears the other, requires only $d<M$.
In the annulus $m\le d<M$, only the farther-reaching civilization can be heard by its partner. A listening link still requires the temporal condition of Equation~(\ref{eq:window}).
This annulus has no counterpart in a homogeneous population, for which $m=M$ (Figure~\ref{fig:geometry}).

This distinction organizes the remainder of the paper.
Mutual listening depends on the minimum of the two ranges, whereas audibility depends on the maximum. Listening and the relay paths built from it (Section~\ref{sec:ladder}) depend on the range of each transmitting civilization.
Some observables therefore depend only on low moments of $P(L,d_{\max})$, while others depend on its detailed shape.
Three limiting families are used throughout: \emph{lifetime-only} ($L$ varies, $d_{\max}$ fixed), \emph{range-only} ($d_{\max}$ varies, $L$ fixed), and \emph{correlated} (both vary together at fixed $\chi$).
We measure the width of each distribution by the coefficient of variation of the quantity that varies: $\mathrm{CV}_L$ for lifetime or $\mathrm{CV}_d=\mathrm{SD}(d_{\max})/\langle d_{\max}\rangle$ for range. In the correlated family, $\mathrm{CV}_d=\mathrm{CV}_L$. Where the distinction does not matter, we use CV for either.
The analytic results of Section~\ref{sec:ladder} hold for any $P$ for which the moments involved are finite,
while Sections~\ref{sec:thresholds} and~\ref{sec:galaxy} evaluate these three cases explicitly.

\section{A hierarchy of moments}
\label{sec:ladder}

\subsection{Mean contact counts}

The expectation of a function $f$ of a single draw $(L,d_{\max})$ from $P$ is denoted by
\begin{equation}
  \mathbb{E}\!\left[\,f(L,d_{\max})\,\right]
  \;\equiv\; \iint f(\ell,\delta)\,P(\ell,\delta)\,\mathrm{d}\ell\,\mathrm{d}\delta ,
  \label{eq:Esingle}
\end{equation}
so that $\mathbb E[L]=\langle L\rangle$ and $\mathbb E[d_{\max}^2] = \langle d_{\max}^2\rangle$.
The corresponding expectation over the active population of Equation~(\ref{eq:lengthbias}) is written $\mathbb E_{\rm act}$, so that $\mathbb E_{\rm act}[f]=\mathbb E[Lf]/\langle L\rangle$.
For a function $f$ of the types of two civilizations, the expectation is
\begin{equation}
\begin{split}
  &\mathbb{E}_{i,j}\!\left[\,f(L_i,d_i,L_j,d_j)\,\right]\\
  &\equiv \iint\!\!\iint f(\ell_i,\delta_i,\ell_j,\delta_j)\,P(\ell_i,\delta_i)\,P(\ell_j,\delta_j)\,\mathrm{d}\ell_i\mathrm{d}\delta_i\mathrm{d}\ell_j\mathrm{d}\delta_j ,
\end{split}
  \label{eq:Eij}
\end{equation}
where the two draws are independent.

Three of the four relations of Paper~III (listening, audibility and mutual listening) are pairwise.
The fourth, relay, is not.
A relay path is a chain of listening links, along which each intermediate civilization forwards the message.
A civilization $j$ that first receives the message at time $s_j$ has a remaining time $t_j+L_j-s_j$ in which to forward it. This is its residual window. It can forward the message only to civilizations $k$ within its own range, $d_{jk}<d_j$, where $d_{jk}$ is the separation of $j$ and $k$.
Relay reachability depends on the message history and is evaluated numerically here.
Audibility and mutual listening define undirected networks, and listening and relay define directed ones.
For each pairwise relation, let $W(d)$ be the total width of the intervals of relative appearance time $\Delta t$ for which the relation holds at separation $d$. From Equation~(\ref{eq:window}),
\begin{equation}
  W_{\rm lis}(d) \;=\; W_{i\to j}(d) \;=\; S\,\mathbf{1}[d<d_i] ,
  \label{eq:wlis}
\end{equation}
\begin{equation}
  W_{\mut}(d) \;=\; \left(S-\frac{2d}{c}\right)_{\!+}\mathbf{1}[d<m] ,
  \label{eq:wmut}
\end{equation}
\begin{equation}
\begin{split}
  W_{\rm aud}(d) &\;=\; W_{i\to j}(d)+W_{j\to i}(d)-W_{\mut}(d)\\
  &\;=\; S\left(\mathbf{1}[d<m]+\mathbf{1}[d<M]\right)-W_{\mut}(d) ,
\end{split}
  \label{eq:waud}
\end{equation}
since audibility is the union of the two directed windows and mutual listening their intersection.
Here $\mathbf 1[\cdot]$ denotes the indicator function, equal to one when the condition inside the brackets holds and to zero otherwise, and $(x)_+=\max(x,0)$.
For a Poisson process of intensity $\lambda$, the mean degree of a pairwise relation $X$ (listening, audibility or mutual listening) is
\begin{equation}
  \langle k\rangle_X \;=\; \lambda\,\mathbb{E}_{i,j}\!\left[\,\int_0^\infty \! W_X(d)\,2\pi d\,\mathrm{d}d\,\right] ,
  \label{eq:degree}
\end{equation}
which follows from the Mecke equation for a marked Poisson process \citep[see, e.g.,][]{LastPenrose2017}. We use it below to calculate mean contact counts.
Unlike in Paper~III, the average is taken over the types of both civilizations as well as over their separation.
Unless stated otherwise, lifetime-integrated degrees are therefore averages over civilization appearances, with types drawn from $P$.
If a civilization is instead selected from the population active at a given epoch, its type is weighted by $L$, as in Equation~(\ref{eq:lengthbias}), so the resulting averages can differ from averages over appearances.

\subsection{One coefficient controls the counts}
\label{sec:counts}

\begin{figure*}
\centering
\includegraphics[width=\textwidth]{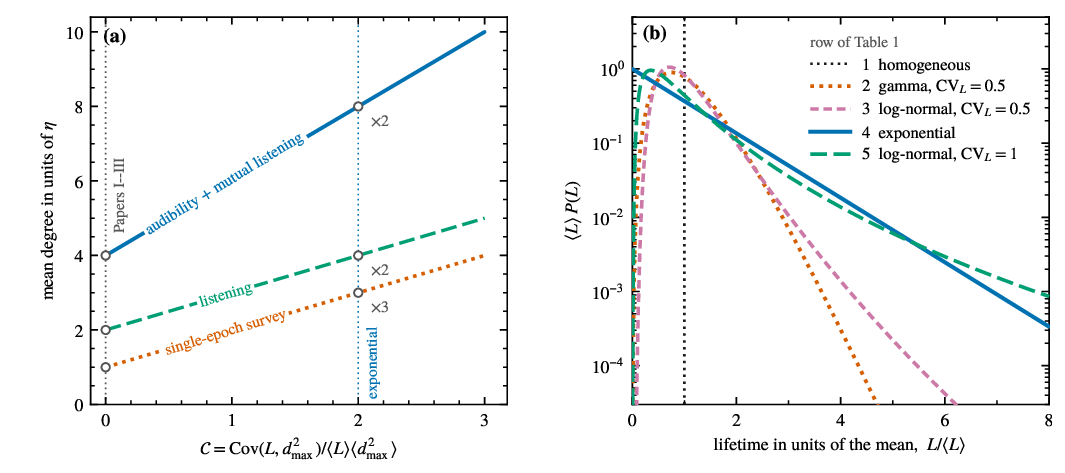}
\caption{(a) The exact count relations of Section~\ref{sec:ladder} as functions of $\mathcal C$.
The homogeneous spacetime model of Paper~III has $\mathcal C=0$.
(b) The lifetime distributions listed in Table~\ref{tab:dists}, all normalized to the same mean lifetime.
The vertical axis is logarithmic, highlighting the tail behaviour that controls the higher moments of the distribution.
The homogeneous population (row 1) is a point mass at $L=\langle L\rangle$, while the exponential benchmark (row 4) appears as a straight line.}
\label{fig:ladder}

\end{figure*}

Substituting Equation~(\ref{eq:wlis}) into Equation~(\ref{eq:degree}) gives the listening count, the mean number of civilizations that a civilization hears during its lifetime:
\begin{align}
  \langle k\rangle_{\rm lis}
  &\;=\; \lambda\,\mathbb{E}_{i,j}\!\left[\,\int_0^{d_i} \! (L_i+L_j)\,2\pi d\,\mathrm{d}d\,\right]
  \notag \\
  &\;=\; \pi\lambda\,\mathbb{E}_{i,j}\!\left[(L_i+L_j)d_i^{2}\right]
  \notag \\
  &\;=\; \pi\lambda\left(\mathbb{E}_{i,j}\!\left[L_i d_i^{2}\right]
       + \mathbb{E}_{i,j}\!\left[L_j d_i^{2}\right]\right)
  \notag \\
  &\;=\; \pi\lambda\left(\mathbb{E}\!\left[L\,d_{\max}^{2}\right]
       + \langle L\rangle\left\langle d_{\max}^{2}\right\rangle\right).
  \label{eq:lisraw}
\end{align}
We write this cross moment in terms of a normalized covariance:
\begin{equation}
\begin{split}
  &\mathcal{C} \;\equiv\;
  \frac{\mathrm{Cov}\!\left(L,\, d_{\max}^{2}\right)}
       {\langle L\rangle\,\left\langle d_{\max}^{2}\right\rangle} ,\\
  &\mathbb{E}\!\left[L\,d_{\max}^{2}\right]
    \;=\; \langle L\rangle\left\langle d_{\max}^{2}\right\rangle\left(1+\mathcal{C}\right) ,
\end{split}
  \label{eq:Cdef}
\end{equation}
where \(\mathcal C\) is the normalized covariance between lifetime and reachable area.
It vanishes whenever lifetime and range are statistically independent, including the homogeneous populations of Papers~I--III.
Substituting Equations~(\ref{eq:eta}) and~(\ref{eq:Cdef}) into Equation~(\ref{eq:lisraw}) gives
\begin{equation}
  \langle k\rangle_{\rm lis} \;=\; \eta\,(2+\mathcal{C}),
  \label{eq:klis}
\end{equation}
which reduces to Paper~III's $\langle k\rangle_{\rm lis}=2\eta$ when $\mathcal C=0$.

The second result concerns audibility and mutual listening.
Their individual counts generally require more information about $P(L,d_{\max})$, but their sum depends only on $\eta$ and $\mathcal C$:
\begin{equation}
  \langle k\rangle_{\rm aud} + \langle k\rangle_{\mut}
  \;=\; 2\,\langle k\rangle_{\rm lis}
  \;=\; 2\eta\,(2+\mathcal{C}) .
  \label{eq:sumrule}
\end{equation}
The first equality holds for every distribution and every geometry, because Equation~(\ref{eq:waud}) gives $W_{\rm aud}+W_{\mut}=W_{i\to j}+W_{j\to i}$ pointwise. The expression in terms of $\eta$ and $\mathcal C$ applies to the spatially uniform planar model.
At fixed $\eta$ and $\mathcal C$, heterogeneity therefore redistributes contacts between audibility and mutual listening without changing their total.

The third result concerns observations.
A civilization is detectable at a given epoch only while its signal shell crosses the observing civilization. At a fixed distance, this crossing lasts for a time equal to the lifetime $L$ of the transmitting civilization.
Under stationary appearances, the light-travel delay shifts this interval without changing its duration. Observable signals therefore have the same lifetime weighting as $P_{\rm act}$, even when their emitters are no longer active. The single-epoch observational count, the mean number of civilizations detectable by an observing civilization at a given epoch, is
\begin{equation}
  \langle k\rangle_{\rm obs}
  \;=\; n\,\pi\,\mathbb{E}_{\rm act}\!\left[d_{\max}^{2}\right]
  \;=\; \pi\lambda\,\mathbb{E}\!\left[L\,d_{\max}^{2}\right]
  \;=\; \eta\,(1+\mathcal{C}),
  \label{eq:kobs}
\end{equation}
instead of the homogeneous value $\eta$.
The factor $1+\mathcal C$ is therefore the observational signature of length-biasing.
If SETI surveys were ideal and complete, the fact that no civilization has yet been detected would constrain the contactability at the Galactocentric radius of the Sun, $R_\odot$. Paper~II derived the reference bound $\eta(R_\odot)\le2.75$ by requiring that this non-detection have a probability of at least 5~per cent. Paper~III adopts it as a benchmark for such a survey, one that detects every transmitter within its detection range, rather than as a limit set by any actual search. The local relation of Equation~(\ref{eq:kobs}) rescales this bound to
\begin{equation}
  \eta(R_\odot) \;\le\; \frac{2.75}{1+\mathcal{C}} .
  \label{eq:bound}
\end{equation}
Equation~(\ref{eq:bound}) is a local reference rescaling of the bound adopted in Papers~II and III, used throughout as a common benchmark for comparing populations. Bounds for the structured disc of Section~\ref{sec:galaxy} require the spatial integral of \ref{app:methods} and are discussed in Section~\ref{sec:firstcontact}.
Figure~\ref{fig:ladder}(a) shows Equations~(\ref{eq:klis}), (\ref{eq:sumrule}) and~(\ref{eq:kobs}) as functions of $\mathcal C$.

For $\mathcal C=0$, Equations~(\ref{eq:klis}) and~(\ref{eq:kobs}) reduce to $\langle k\rangle_{\rm lis}=2\eta$ and $\langle k\rangle_{\rm obs}=\eta$, and the sum in Equation~(\ref{eq:sumrule}) to $4\eta$. These are the homogeneous spacetime relations derived in Paper~III.
The condition $\mathcal C=0$ is satisfied whenever lifetime and range are statistically independent.
These results therefore do not require the homogeneity assumed in Papers~I--III; independence of lifetime and range is sufficient.

These unchanged counts do not imply that a detected civilization has the same probability of still being active.
A civilization $j$ at distance $d$ from an observing civilization $i$ is detected by $i$ while the signal shell of $j$ crosses $i$, which takes a time $L_j$. Civilization $j$ is still active only during the first $(L_j-d/c)_+$ of that interval. The probability $P_{\rm live}$ that a detected civilization is still active is therefore
\begin{equation}
  P_{\rm live} \;=\;
  \frac{\mathbb{E}\!\left[\int_0^{d_{\max}}\left(L-d/c\right)_{+}\,2d\,\mathrm{d}d\right]}
       {\mathbb{E}\!\left[L\,d_{\max}^{2}\right]} ,
  \label{eq:plive}
\end{equation}
where $L$ and $d_{\max}$ are those of the transmitting civilization and $\mathbb E$ is the expectation of Equation~(\ref{eq:Esingle}).
For a homogeneous population it equals the reciprocity $r(\chi)$, the fraction of listening links that also have a reverse listening link \citep{GarlaschelliLoffredo2004}. Paper~III gives $r(\chi)=1-2\chi/3$ for $\chi\le1$ and $r(\chi)=1/(3\chi^{2})$ for $\chi\ge1$.
With a spread in lifetime, these two probabilities need not remain equal.
For example, consider independent exponential lifetimes at the common range $d_{\max}=c\langle L\rangle$. Here $\mathcal C=0$, so the listening and single-epoch counts keep their homogeneous values. However, Equation~(\ref{eq:plive}) gives $P_{\rm live}=2(1-2/\mathrm{e})=0.528$. The reciprocity of the same population, $\langle k\rangle_{\mut}/\langle k\rangle_{\rm lis}$, is $1-4/\mathrm{e}^{2}=0.459$. The homogeneous value of both quantities at $\chi=1$ is $1/3$.
A civilization whose lifetime is shorter than the light-travel time $d/c$ is no longer active when its signal arrives. Longer lifetimes allow a longer overlap between detectability and continued activity, and detection itself is weighted by $L$.
At a common range and fixed mean lifetime, $(L-d/c)_+$ is convex in $L$, so adding a spread in lifetime cannot lower $P_{\rm live}$. It raises this probability in the exponential example above, even though the listening and single-epoch observational counts are unchanged.

Audibility and mutual listening behave differently because they depend on the maximum and minimum of the two ranges.
In the range-only comparisons at fixed mean reachable area, a spread can increase audibility and reduce mutual listening. In the lifetime-only comparisons at fixed mean lifetime, a spread can have the opposite effect.
Their effects are constrained by the sum rule and may cancel.
A particularly strong result follows for the lifetime-only population.
For a lifetime distribution that is not concentrated at a single value, all four counts (listening, audibility, mutual listening and the single-epoch observational count) remain identical to their homogeneous values if and only if
\begin{equation}
  \chi_{\min} \;\equiv\; \frac{d_0}{c\,L_{\min}} \;\le\; 1 ,
  \label{eq:threshold}
\end{equation}
where $d_0$ is the common range and $L_{\min}$ is the lower limit of the lifetime distribution. Thus the common range must not exceed $cL$ for any allowed lifetime. For a distribution extending down to zero, this condition cannot hold at a nonzero range.
As a benchmark, Paper~III adopts a terrestrial planetary radar observed with a near-term receiver such as SKA1-Mid \citep{Sheikh2025}, which is detectable to about 12~kly. With the reference communicative lifetime of Paper~II, $L\simeq6.1\times10^{3}$~yr, this gives $\chi\simeq2$. Since $L_{\min}$ is shorter than the mean lifetime, $\chi_{\min}$ is larger still, so the condition is not satisfied.
The counts therefore constrain only a limited part of the information contained in $P(L,d_{\max})$.

\subsection{Ranges set by both sides of the link}
\label{sec:bothsides}
Equation~(\ref{eq:window}) treats detectability as a property of the transmitting civilization.
More generally, detectability is a property of the pair.
If civilization $i$ transmits with effective isotropic radiated power $\mathrm{EIRP}_i$ and civilization $j$ has minimum detectable flux $F_{\min,j}$, then
\begin{equation}
\begin{split}
  &d_{\max,ij}^{2} \;=\; \frac{\mathrm{EIRP}_i}{4\pi F_{\min,j}} \;\equiv\; a_i\,b_j ,\\
  &a_i \;\equiv\; \frac{\mathrm{EIRP}_i}{4\pi} ,
  \qquad
  b_j \;\equiv\; \frac{1}{F_{\min,j}} ,
\end{split}
  \label{eq:linkbudget}
\end{equation}
with a transmitter factor $a_i$ and a receiver factor $b_j$. In this extension, averages are over the joint distribution of $L$, $a$ and $b$; different civilizations remain independent.
Equation~(\ref{eq:window}) is the special case of a common receiver sensitivity, $d_{\max,ij}=d_i$. The alternative convention $d<d_j$ is equivalent under exchange of the two civilizations, and it leaves the distributions of the mutual-listening and audibility networks unchanged.
The results of Section~\ref{sec:counts} extend directly to this receiver-dependent range.
For the pair range $d_{\max,ij}^{2}=a_ib_j$ of Equation~(\ref{eq:linkbudget}), the radial integral yields $\pi a_i b_j(L_i+L_j)$.
With $\eta = \pi\lambda \langle L\rangle \langle a\rangle \langle b\rangle$, the coefficient of Equation~(\ref{eq:Cdef}) becomes
\begin{equation}
\begin{split}
  \mathcal{C} &\;=\; \mathcal{C}_{\rm tx} + \mathcal{C}_{\rm rx} ,\\
  \mathcal{C}_{\rm tx} &\;=\; \frac{\mathrm{Cov}(L,a)}{\langle L\rangle\langle a\rangle} ,
  \qquad
  \mathcal{C}_{\rm rx} \;=\; \frac{\mathrm{Cov}(L,b)}{\langle L\rangle\langle b\rangle} .
\end{split}
  \label{eq:twosided}
\end{equation}
Equations~(\ref{eq:klis}) and~(\ref{eq:sumrule}) therefore remain unchanged, provided $\mathcal C$ is interpreted as the sum of the transmitter and receiver contributions.
The single-epoch count is different, because an observing civilization at a given epoch is itself drawn from the active population.
A particular observing civilization $j$ detects $\langle k\rangle_{{\rm obs},j}=\eta_j(1+\mathcal C_{\rm tx})$, where $\eta_j=\pi\lambda\langle L\rangle\langle a\rangle b_j$ is the contactability for that civilization's own receiver factor. The local reference bound of Equation~(\ref{eq:bound}) therefore applies with $\eta$ replaced by $\eta_j$ and $\mathcal C$ by $\mathcal C_{\rm tx}$. Averaged over the active population, the count becomes $\eta(1+\mathcal C_{\rm tx})(1+\mathcal C_{\rm rx})$.
Except in this subsection, we assume a common receiver sensitivity, for which $\mathcal C_{\rm rx}=0$.

\subsection{Candidate lifetime distributions}
\label{sec:exponential}

\begin{table*}
\centering
\caption{Candidate lifetime distributions for the correlated case $d_{\max}=\chi cL$ and the corresponding contact counts.
The coefficient $\mathcal C$ is given by Equation~(\ref{eq:Cclosed});
the counts follow from Equations~(\ref{eq:klis}), (\ref{eq:sumrule}), (\ref{eq:kobs}), and~(\ref{eq:bound}).
The first row is the homogeneous population of Paper~III; $k$ in the gamma-distribution row is its shape parameter.
The final column gives the local reference bound of Equation~(\ref{eq:bound}), the rescaling of $\eta(R_\odot)\le2.75$ (Papers~II and III), and not a bound computed for a structured disc.
Row numbers correspond to the curves in Figure~\ref{fig:ladder}(b).}
\label{tab:dists}
\begin{adjustbox}{max width=\textwidth}
\begin{tabular}{clccccccc}
\hline
 & Distribution & $\mathrm{CV}_L$ & $\gamma_1$ & $\mathcal C$ &
$\dfrac{\langle k\rangle_{\rm lis}}{\eta}$ &
$\dfrac{\langle k\rangle_{\rm aud}+\langle k\rangle_{\mut}}{\eta}$ &
$\dfrac{\langle k\rangle_{\rm obs}}{\eta}$ &
$\eta(R_\odot)\le$ \\
\hline
1 & homogeneous        & 0    & ---   & 0     & 2.00 & 4.00  & 1.00 & 2.75 \\
2 & gamma, $k=4$       & 0.5  & 1.000 & 0.500 & 2.50 & 5.00  & 1.50 & 1.83 \\
3 & log-normal         & 0.5  & 1.625 & 0.563 & 2.56 & 5.13  & 1.56 & 1.76 \\
4 & exponential        & 1    & 2.000 & 2.000 & 4.00 & 8.00  & 3.00 & 0.92 \\
5 & log-normal         & 1    & 4.000 & 3.000 & 5.00 & 10.00 & 4.00 & 0.69 \\
\hline
\end{tabular}
\end{adjustbox}
\end{table*}

To evaluate $\mathcal C$ explicitly, consider the correlated population of Section~\ref{sec:model}, for which $d_{\max} = \chi cL$.
Substituting this relation into Equation~(\ref{eq:Cdef}), and using $\langle L^{2}\rangle=\langle L\rangle^{2}(1+\mathrm{CV}_L^{2})$ and $\langle L^{3}\rangle=\langle L\rangle^{3}(1+3\mathrm{CV}_L^{2}+\gamma_1\mathrm{CV}_L^{3})$, gives
\begin{equation}
  \mathcal{C} \;=\; \frac{\langle L^{3}\rangle}
                         {\langle L\rangle\langle L^{2}\rangle} - 1
              \;=\; \frac{2\,\mathrm{CV}_L^{2}
                          + \gamma_1\,\mathrm{CV}_L^{3}}
                         {1+\mathrm{CV}_L^{2}} ,
  \label{eq:Cclosed}
\end{equation}
where $\gamma_1$ is the skewness of the lifetime distribution,
\begin{equation}
  \gamma_1 \;=\; \frac{\mathbb{E}\!\left[\left(L-\langle L\rangle\right)^{3}\right]}
                        {\mathrm{SD}(L)^{3}} .
  \label{eq:skew}
\end{equation}
Thus the contact counts depend not only on the spread of the distribution but also on its asymmetry.

A convenient benchmark is the exponential distribution,
\begin{equation}
  P(L) \;=\; \frac{1}{\langle L\rangle}\,
    \mathrm{e}^{-L/\langle L\rangle} ,
  \label{eq:Pexp}
\end{equation}
which has a constant hazard rate: while a civilization is active, its chance per unit time of ending communication does not change.
For this distribution $\mathrm{CV}_L=1$ and $\gamma_1=2$. With range proportional to lifetime, Equation~(\ref{eq:Cclosed}) therefore gives $\mathcal C=2$.
The listening count becomes $4\eta$ instead of $2\eta$,
the sum $\langle k\rangle_{\rm aud} +\langle k\rangle_{\rm mut}$ becomes $8\eta$ instead of $4\eta$,
and the observational count $\langle k\rangle_{\rm obs}$ increases from $\eta$ to $3\eta$.
Equation~(\ref{eq:bound}) correspondingly tightens the local reference bound from 2.75 to 0.92.
These factors are marked at $\mathcal C=2$ in Figure~\ref{fig:ladder}(a).
With this lifetime--range coupling, even the exponential benchmark changes the contact counts and the reference bound by factors of two to three.

The exponential distribution is only a benchmark, however.
Two other standard choices are the gamma and log-normal distributions, which can share the same mean and CV while having different skewness.
They therefore generally give different values of $\mathcal C$ and different contact counts.
A log-normal distribution can arise approximately when a quantity is the product of many independent positive factors \citep{Maccone2010}. A log-normal distribution has also been found for the magnitudes of terrestrial mass extinctions \citep{Tsumura2020}.

Table~\ref{tab:dists} and Figure~\ref{fig:ladder}(b) illustrate this explicitly.
At fixed $\mathrm{CV}_L=1$, the exponential distribution gives $\mathcal C=2$ whereas the log-normal distribution gives $\mathcal C=3$.
The mean and variance alone are therefore insufficient. In Equation~(\ref{eq:Cclosed}), the variance contributes through $\mathrm{CV}_L^2$, while skewness contributes through $\gamma_1\mathrm{CV}_L^3$.
Section~\ref{sec:thresholds} examines which features of $P(L)$ matter for connectivity.

\subsection{What the mean lifetime determines}
\label{sec:hierarchy}

The results of this section answer the central question in three tiers.
They assume a stationary appearance process, a spatially uniform planar population, a common receiver sensitivity and finite values of the moments involved. The receiver-dependent extension of Section~\ref{sec:bothsides} adds a second covariance.

First, at a given appearance rate the mean lifetime alone determines the steady-state abundance, exactly as the Drake equation states.

Second, the contactability $\eta$, which is proportional to $\langle L\rangle\langle d_{\max}^{2}\rangle$, and the single normalized covariance $\mathcal C$ determine the lifetime-integrated listening count, the single-epoch observational count, the sum of the audibility and mutual-listening counts and the rescaled local reference bound (Equations~(\ref{eq:klis})--(\ref{eq:bound})).
No other property of $P(L,d_{\max})$ enters these quantities. For $\mathcal C=0$, these quantities obey the same relations to $\eta$ as in the homogeneous spacetime model of Paper~III.
When range is proportional to lifetime, $\eta$ involves the second lifetime moment and $\mathcal C$ the third.
With $d_{\max}=\chi cL$ and $\lambda=D/(\pi R^{2})$,
\begin{equation}
  \eta \;=\; \frac{\chi^{2}c^{2}D}{R^{2}}\,
             \langle L\rangle\langle L^{2}\rangle
     \;=\; \frac{\chi^{2}c^{2}D}{R^{2}}\,
           \langle L\rangle^{3}\left(1+\mathrm{CV}_L^{2}\right),
  \label{eq:drake}
\end{equation}
so at fixed $\chi$, $D$, $R$ and mean lifetime, the scaling $\eta\propto L^{3}$ of Paper~I gains the factor $1+\mathrm{CV}_{L}^{2}$. This illustration fixes $\chi$, rather than the mean reachable area used in the standard population comparisons. Equation~(\ref{eq:Cclosed}) also shows that $\mathcal C$ depends on the skewness term $\gamma_1\mathrm{CV}_{L}^{3}$.

Third, the remaining quantities require further information about the distribution. The individual audibility and mutual-listening counts depend on both lifetime windows and the minimum and maximum of the two ranges. The probability $P_{\rm live}$ that a detected civilization is still active also requires more information (Equation~\ref{eq:plive}). As Sections~\ref{sec:thresholds} and~\ref{sec:galaxy} show, the same is true of the percolation thresholds of all four relations, the position and width of the Galactic frontiers, and which civilizations forward relayed messages.
The directed thresholds follow the listening count closely in the examples studied (Section~\ref{sec:shape}), but they are not determined by $\eta$ and $\mathcal C$.

These three tiers form the hierarchy of the title.
The second tier makes useful predictions possible even when the full distribution is unknown: beyond $\eta$, these counts and the reference bound require only one covariance. Connectivity requires further information about the distribution.


\section{Connectivity thresholds}
\label{sec:thresholds}

\subsection{What is measured}
Contact counts and connectivity are distinct quantities.
A population may have many contacts while remaining fragmented,
and the transition between the two regimes is the percolation threshold in $\eta$ identified in Papers~I--III.
As is usual in continuum percolation, no closed form is known for these thresholds, for either homogeneous or heterogeneous populations \citep{MeesterRoy1996,Penrose2003}. We therefore measure them numerically.
Two procedures are used, because the four relations do not all have the same kind of transition.
For the undirected networks, audibility and mutual listening, we use isotropic finite-size scaling. Their thresholds are measured in boxes of four sizes and extrapolated to infinite box size with the isotropic correlation-length exponent.
The directed networks, listening and relay, are anisotropic in space and time (Paper~III). The fixed-aspect-ratio extrapolation used for the undirected networks is therefore biased when applied to them. Instead, we locate their thresholds from how the survival time of the reachable set scales with box size. We bracket the dynamic exponent without assigning a universality class (Paper~III).
\ref{app:methods} describes both procedures, their uncertainties, and their validation against independent numerical benchmarks.
One result of that validation is important here. The absolute undirected thresholds have a systematic uncertainty floor of about 1.5~per cent, which arises from the choice of box sequence. The absolute directed thresholds have an estimator offset of about 1--1.5~per cent relative to independent numerical benchmark values at $\bar\chi\to0$.
Both are expected to cancel largely, though not necessarily completely, in ratios formed within a common procedure. All ratios quoted below are of this kind.

\subsection{What heterogeneity does to the thresholds}

\begin{table*}
\centering
\caption{Percolation thresholds $\eta_{\rm c}$ for the three limiting populations at $\bar{\chi}=0.5$ (Section~\ref{sec:thresholds}), for log-normal distributions with $\mathrm{CV}=0.5$ and $1$ ($\mathrm{CV}_L$, or $\mathrm{CV}_d$ for the range-only population); $\gamma_1$ and $\mathcal C$ are the realized values after discretization.
Undirected thresholds (audibility, mutual listening) are extrapolated from the box set $B=10,13,16,20$ with bootstrap uncertainties; directed thresholds (listening, relay) are from the survival-time scaling, with uncertainties combining the bracket on the dynamic exponent ($1.70\le z\le2.00$ for relay, $z=1$ and 2 for listening), the density grid and the sampling error of the medians (\ref{app:methods}).
The first row gives the homogeneous threshold, $\eta_{\rm c}^{\rm hom}$; other entries are the ratios $\eta_{\rm c}/\eta_{\rm c}^{\rm hom}$.
Bold entries differ from unity by more than 20~per cent.}
\label{tab:thresholds}
\small
\begin{adjustbox}{max width=\textwidth}
\begin{tabular}{lcccc}
\hline
population & audibility & listening & relay & mutual listening\\
\hline
homogeneous     & $0.9718\pm0.0083$ & $1.193\pm0.019$ & $1.303\pm0.016$ & $2.0278\pm0.0166$\\
\hline
\multicolumn{5}{l}{\emph{ratio to homogeneous, $\mathrm{CV}=0.5$:\ \ $\gamma_1=1.24$, $\mathcal C=0.524$ (correlated)}}\\
lifetime-only   & $0.970(12)$ & $0.967(14)$ & $0.973(15)$ & $0.904(10)$\\
range-only      & $\mathbf{0.682(10)}$ & $0.987(16)$ & $0.978(14)$ & $\mathbf{1.581(18)}$\\
correlated      & $\mathbf{0.494(8)}$ & $\mathbf{0.699(16)}$ & $\mathbf{0.703(10)}$ & $0.911(13)$\\
\hline
\multicolumn{5}{l}{\emph{ratio to homogeneous, $\mathrm{CV}=1$:\ \ $\gamma_1=2.19$, $\mathcal C=2.10$ (correlated)}}\\
lifetime-only   & $0.911(11)$ & $0.890(13)$ & $0.911(13)$ & $\mathbf{0.742(9)}$\\
range-only      & $\mathbf{0.454(14)}$ & $0.914(25)$ & $0.922(13)$ & $\mathbf{2.407(28)}$\\
correlated      & $\mathbf{0.197(6)}$ & $\mathbf{0.363(11)}$ & $\mathbf{0.364(5)}$ & $\mathbf{0.369(8)}$\\
\hline
\end{tabular}
\end{adjustbox}
\end{table*}

\begin{figure*}
\centering
\includegraphics[width=\textwidth]{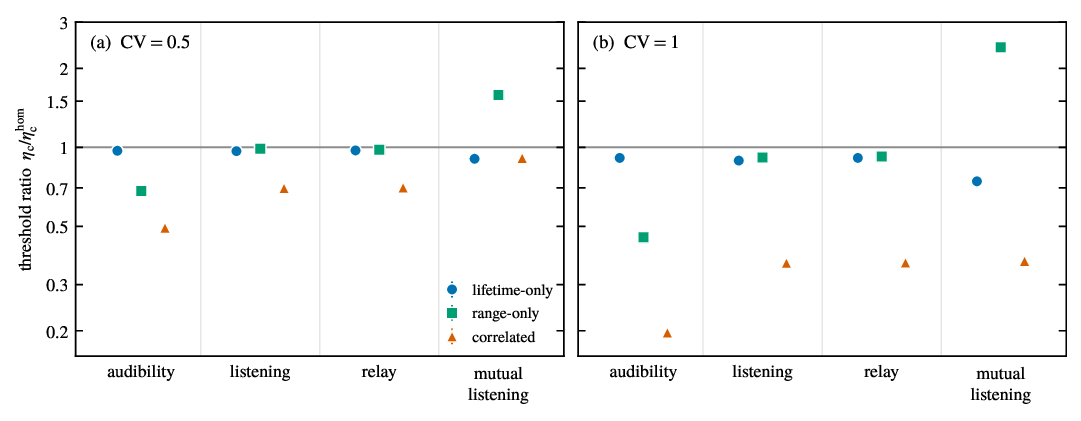}
\caption{Threshold ratios $\eta_{\rm c}/\eta_{\rm c}^{\rm hom}$ of Table~\ref{tab:thresholds} for the four contact relations, at (a) $\mathrm{CV}=0.5$ and (b) $\mathrm{CV}=1$, for the lifetime-only (circles), range-only (squares) and correlated (triangles) log-normal populations at $\bar\chi=0.5$.
The vertical axis is logarithmic, and the horizontal line marks the homogeneous population.
Error bars, mostly smaller than the symbols, are the uncertainties of Table~\ref{tab:thresholds}.}
\label{fig:thresholds}

\end{figure*}

Table~\ref{tab:thresholds} and Figure~\ref{fig:thresholds} give the thresholds for the three limiting populations of Section~\ref{sec:model}. We use the log-normal distributions of Table~\ref{tab:dists} at $\mathrm{CV}=0.5$ and $1$, with $\bar{\chi}=0.5$. We choose this value of the population reach ratio because the numerical procedure is validated against Paper~III there (\ref{app:methods}).
We express each heterogeneous threshold as the ratio $\eta_{\rm c}/\eta_{\rm c}^{\rm hom}$, where $\eta_{\rm c}^{\rm hom}$ is the homogeneous threshold for the same relation.
The distributions are discretized into 24 equiprobable values (\ref{app:methods}). This shortens the upper tail. The results apply to these discretized populations, whose realized moments are listed in the table; the corresponding continuous distributions may give quantitatively different thresholds.
The table establishes the direction and relative size of the effects produced by heterogeneity, rather than providing an observational prediction.

The correlated population produces the largest changes.
At $\mathrm{CV}_L=0.5$ it lowers the audibility, listening and relay thresholds by 30--51~per cent, while at $\mathrm{CV}_L=1$ all four thresholds fall by 63--80~per cent.
Correlated heterogeneity therefore makes large-scale connectivity substantially easier.
Degree heterogeneity is known to play a related role in randomly wired undirected networks. There, a larger second moment of the degree at fixed mean degree favours a giant component \citep{MolloyReed1995}, and broad degree distributions can make such networks more robust to the random removal of nodes \citep{Cohen2000,Callaway2000}.
This provides only a qualitative analogy: the spatial, temporal and causal constraints of the present networks require their thresholds to be measured directly.

The range-only population reveals the mechanism most clearly.
Because audibility depends on $\max(d_i,d_j)$ and mutual listening on $\min(d_i,d_j)$,
a spread in range lowers the audibility threshold while raising the mutual-listening threshold (Figure~\ref{fig:thresholds}, squares).
At $\mathrm{CV}_d=1$, the former falls by 55~per cent while the latter more than doubles.
The impact of heterogeneity therefore depends on the degree of mutuality required by the network.
The range-only mutual-listening threshold requires the largest extrapolation in the table. The direction and approximate size of its change are secure, but its third digit is not.

The lifetime-only population produces much smaller effects.
The directed thresholds move by only 3~per cent at $\mathrm{CV}_L=0.5$ and by 9--11~per cent at $\mathrm{CV}_L=1$.
Mutual listening shifts more because its window $(S-2d/c)_+$ is non-linear in the lifetimes. Its count changes once the condition $\chi_{\min}\le1$ is violated, as it is for the distributions used in the table (Section~\ref{sec:counts}). The listening count, however, stays fixed because $\mathcal C=0$.

\begin{table*}
\centering
\caption{Percolation thresholds $\eta_{\rm c}$ for five distribution families sharing the same mean and $\mathrm{CV}=0.5$,
evaluated for the three limiting populations of Section~\ref{sec:model} at $\bar{\chi}=0.5$ using the procedure of Table~\ref{tab:thresholds}.
The two asymmetric two-point distributions place a minority of 25~per cent below the mean or of 10~per cent above it.
The skewness $\gamma_1$ refers to the varying quantity ($L$ or $d_{\max}$) and is the realized value after discretization.
The normalized covariance $\mathcal C$ vanishes identically for the lifetime-only and range-only populations.
The first row gives the homogeneous threshold, $\eta_{\rm c}^{\rm hom}$; all other entries are the ratios $\eta_{\rm c}/\eta_{\rm c}^{\rm hom}$, with uncertainties as in Table~\ref{tab:thresholds}.
The spread is defined as the difference between the largest and smallest ratios divided by the mean of all five ratios.}
\label{tab:shapes}
\small
\setlength{\tabcolsep}{2.5pt}
\begin{adjustbox}{max width=\textwidth}
\begin{tabular}{lcccccc}
\hline
distribution & $\gamma_1$ & $\mathcal C$ & audibility & listening & relay & mutual listening\\
\hline
homogeneous & & & $0.9718\pm0.0083$ & $1.193\pm0.019$ & $1.303\pm0.016$ & $2.0278\pm0.0166$\\
\hline
\multicolumn{7}{l}{\emph{lifetime-only, ratio to homogeneous}}\\
two-point, 25\% below & $-1.15$ & $0$ & $0.968(12)$ & $0.964(14)$ & $0.968(14)$ & $0.908(10)$\\
two-point, symmetric & $+0.00$ & $0$ & $0.976(12)$ & $0.962(14)$ & $0.971(15)$ & $0.908(11)$\\
gamma & $+0.85$ & $0$ & $0.967(12)$ & $0.959(15)$ & $0.969(14)$ & $0.910(11)$\\
log-normal (Table~\ref{tab:thresholds}) & $+1.24$ & $0$ & $0.970(12)$ & $0.967(14)$ & $0.973(15)$ & $0.904(10)$\\
two-point, 10\% above & $+2.67$ & $0$ & $0.964(12)$ & $0.972(15)$ & $0.973(15)$ & $0.915(11)$\\
\emph{spread} & & & $1\%$ & $1\%$ & $1\%$ & $1\%$\\
\hline
\multicolumn{7}{l}{\emph{range-only, ratio to homogeneous}}\\
two-point, 25\% below & $-1.15$ & $0$ & $0.832(11)$ & $0.981(14)$ & $0.983(14)$ & $1.097(13)$\\
two-point, symmetric & $+0.00$ & $0$ & $0.743(10)$ & $0.985(14)$ & $0.974(14)$ & $1.290(16)$\\
gamma & $+0.85$ & $0$ & $0.691(10)$ & $0.991(15)$ & $0.977(14)$ & $1.548(19)$\\
log-normal (Table~\ref{tab:thresholds}) & $+1.24$ & $0$ & $0.682(10)$ & $0.987(16)$ & $0.978(14)$ & $1.581(18)$\\
two-point, 10\% above & $+2.67$ & $0$ & $0.627(10)$ & $0.991(16)$ & $0.987(14)$ & $1.510(17)$\\
\emph{spread} & & & $29\%$ & $1\%$ & $1\%$ & $34\%$\\
\hline
\multicolumn{7}{l}{\emph{correlated, ratio to homogeneous}}\\
two-point, 25\% below & $-1.15$ & $0.285$ & $0.747(10)$ & $0.788(12)$ & $0.790(11)$ & $0.746(9)$\\
two-point, symmetric & $+0.00$ & $0.400$ & $0.630(9)$ & $0.732(11)$ & $0.732(11)$ & $0.699(9)$\\
gamma & $+0.85$ & $0.485$ & $0.519(8)$ & $0.720(10)$ & $0.722(10)$ & $0.889(12)$\\
log-normal (Table~\ref{tab:thresholds}) & $+1.24$ & $0.524$ & $0.494(8)$ & $0.699(16)$ & $0.703(10)$ & $0.911(13)$\\
two-point, 10\% above & $+2.67$ & $0.667$ & $0.405(9)$ & $0.653(15)$ & $0.657(9)$ & $0.726(11)$\\
\emph{spread} & & & $61\%$ & $19\%$ & $18\%$ & $27\%$\\
\hline
\end{tabular}
\end{adjustbox}
\end{table*}

Heterogeneity also enters through the critical lifetime $\langle L\rangle_{\rm c}$, the mean lifetime at which the contactability reaches a given threshold $\eta_{\rm c}$.
For the correlated family $d_{\max}=\chi cL$, solving Equation~(\ref{eq:drake}) for that lifetime at fixed $\chi$, $D$ and $R$ gives
\begin{equation}
  \langle L\rangle_{\rm c} \;\propto\;
  \left[\,\frac{\eta_{\rm c}}{1+\mathrm{CV}_{L}^{2}}\,\right]^{1/3} ,
  \label{eq:Lcrit}
\end{equation}
so at a fixed per-civilization reach ratio $\chi$, the variance factor lowers the mean lifetime needed to reach a given $\eta_{\rm c}$. The threshold $\eta_{\rm c}$ itself also depends on the population.
Table~\ref{tab:thresholds} is evaluated instead at fixed $\bar\chi=\chi\,(1+\mathrm{CV}_L^2)^{1/2}$, for which Equation~(\ref{eq:drake}) reads $\eta\propto\bar\chi^{2}\langle L\rangle^{3}$ and the variance factor is already absorbed.
At fixed $\bar\chi$ the critical lifetime therefore scales as $\eta_{\rm c}^{1/3}$, and a threshold ratio $\eta_{\rm c}/\eta_{\rm c}^{\rm hom}$ from the table converts to $\langle L\rangle_{\rm c}/\langle L\rangle_{\rm c}^{\rm hom}=(\eta_{\rm c}/\eta_{\rm c}^{\rm hom})^{1/3}$ without a further factor $1+\mathrm{CV}_L^2$. Applying Equation~(\ref{eq:Lcrit}) to the ratios of the table would count the variance twice.

\subsection{How much of $P$ must be specified}
\label{sec:shape}

Table~\ref{tab:thresholds} groups the results by CV, but CV alone need not determine the thresholds.
To test this directly, Table~\ref{tab:shapes} compares five distribution families with the same mean and $\mathrm{CV}=0.5$ but different skewness. These are a symmetric two-point distribution, two asymmetric two-point distributions, and the gamma and log-normal distributions. In the asymmetric distributions, a minority of 25~per cent lies below the mean or a minority of 10~per cent lies above it.
For lifetime-only populations the thresholds vary by only about 1~per cent, within the statistical uncertainty, so no dependence on distributional shape is detected.
The range-only and correlated populations behave differently: their thresholds vary across the five families by up to 34 and 61~per cent, respectively, so CV alone does not fix them.

The two cases have different origins.
For correlated populations, most of the variation is carried by $\mathcal C$, which depends on the third moment through Equation~(\ref{eq:Cclosed}).
We can instead compare the mean listening degree at each transition, $\langle k\rangle_{\rm lis,c}=\eta_{\rm c}(2+\mathcal C)$ (Equation~(\ref{eq:klis})). These degrees vary by only 3~per cent, whereas the listening and relay thresholds vary by 18--19~per cent. The listening count therefore already captures most of the variation.
For range-only populations, by contrast, $\mathcal C=0$ identically.
Instead, the variation comes from the maximum and minimum ranges, $\max(d_i,d_j)$ and $\min(d_i,d_j)$, in the audibility and mutual-listening conditions.
The spatial condition for each directed link uses only the transmitting civilization's range. In the tested range-only families, the directed thresholds are much less sensitive to distributional shape.
These comparisons show that a mean and a CV are not sufficient to predict the audibility and mutual-listening thresholds, whose link conditions involve both ranges.


\section{Application to the Galactic disc}
\label{sec:galaxy}

The previous sections described properties of the model itself. Here those results are applied to the Galactic framework of Papers~II and III.
The reference model places civilizations in an exponential stellar disc with uniform habitability.
Galactic Habitable Zone (GHZ) \citep{Gonzalez2001,Lineweaver2004} variants are considered in Section~\ref{sec:ghz}.
The populations are the log-normal distributions of Section~\ref{sec:thresholds},
with $\langle L\rangle$ and $\langle d_{\max}^{2}\rangle$ fixed at their homogeneous values and $\bar\chi=1$.

\begin{figure*}
\centering
\includegraphics[width=\textwidth]{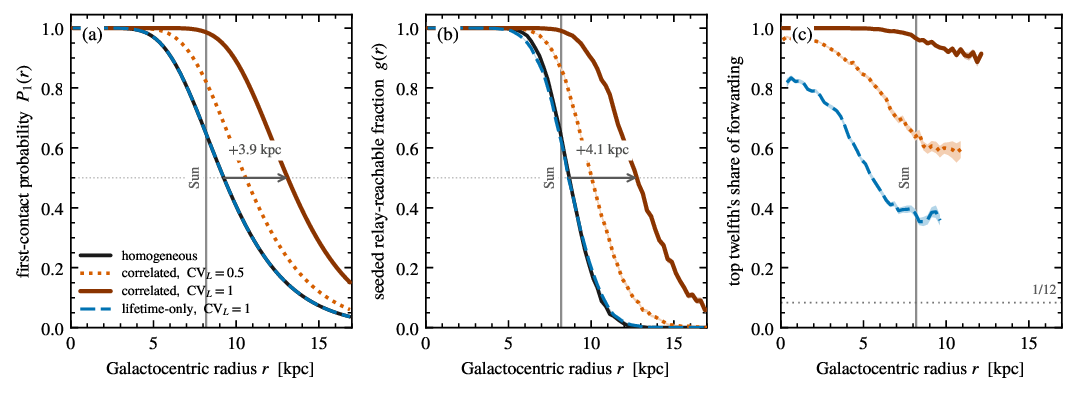}
\caption{
Results for the log-normal populations of Table~\ref{tab:thresholds}, here at $\bar\chi=1$, evaluated in the reference Galactic model of Papers~II and III with $\eta(R_\odot)=1$.
(a) First-contact probability $P_1(r)$, the probability that a civilization at Galactocentric radius $r$ detects at least one other civilization at a given epoch.
(b) Seeded relay-reachable fraction $g_{\rm seed}$ of the civilizations appearing at radius $r$, reached by relay from the dense band of the disc.
(c) Share of forwarding assignments made to the longest-lived twelfth of the population by appearance. In the earliest-arrival relay trees, each recorded forwarding assignment links a recipient to the civilization that first delivered its message. Assignments are binned by the radius of the forwarding civilization. We show only bins with at least 3~per cent of the largest bin count.
The dotted line marks that subgroup's share of appearances, $1/12$; its share of the civilizations active at an epoch is larger, 18 and 31~per cent for $\mathrm{CV}_L=0.5$ and 1.
Shaded bands in (b) and (c) show the 16th--84th percentile range of a bootstrap over the 40 realizations.
}
\label{fig:profile}

\end{figure*}

\subsection{First contact}
\label{sec:firstcontact}

The first question is local: can a civilization detect at least one other civilization at a given epoch?
The detectable civilizations form a thinned Poisson process, so the probability of at least one detection is $P_1(r) = 1-\mathrm{e}^{-\langle k\rangle_{\rm obs}(r)}$,
where $\langle k\rangle_{\rm obs}(r)$ is the single-epoch observational count computed from the spatial integral in \ref{app:disc}. It reduces to the local expression $\eta(r)(1+\mathcal C)$ of Equation~(\ref{eq:kobs}) where the density varies little over the relevant detection ranges.
In the homogeneous model, $P_1(R_\odot)=0.648$, and the first-contact frontier ($P_1=1/2$) lies at 9.25~kpc.
Correlated heterogeneity substantially increases both quantities. For the log-normal populations,
$P_1(R_\odot)$ rises to 0.821 and 0.986 for $\mathrm{CV}_L=0.5$ and 1,
while the corresponding frontier moves outward to 10.58 and 13.11~kpc (Figure~\ref{fig:profile}(a)).
The lifetime-only population leaves $P_1(r)$ unchanged because both the common range and the mean lifetime are fixed, and the lifetime distribution is independent of position.

These values should not be interpreted as predictions for the real Galaxy.
They assume the reference normalization $\eta(R_\odot)=1$, which Papers~II and III chose to place the Sun near the frontier; it is not an estimate. For the correlated population at $\mathrm{CV}_L=1$, this normalization even exceeds the local reference bound of Equation~(\ref{eq:bound}), 0.89.
In the disc itself the local relation does not hold exactly.
At $\eta(R_\odot)=1$, the spatial integral gives $\langle k\rangle_{\rm obs}(R_\odot)=1.04$, 1.72 and 4.26 for the homogeneous population and the correlated populations with $\mathrm{CV}_L=0.5$ and 1, respectively. The local expression $\eta(1+\mathcal C)$ gives 1, 1.52 and 3.10 instead. The difference arises because large ranges reach into the denser inner disc.
If, within this Poisson model, a non-detection is required to have a probability of at least 5~per cent, then $\langle k\rangle_{\rm obs}(R_\odot)\le\ln20$, which gives $\eta(R_\odot)\le2.87$, 1.74 and 0.70 for the three populations.
These values illustrate the disc model and are not the reference bound of Paper~II, which was derived for a finite population.
In the disc, a correlated spread in lifetime therefore tightens the non-detection bound more strongly than the local relation suggests, by a factor of 4.1 at $\mathrm{CV}_L=1$ rather than 3.1.
Changing the normalization shifts the absolute probabilities and frontier locations,
but the outward displacement produced by heterogeneity remains nearly unchanged: between $\eta(R_\odot)=1$ and 0.1 the first-contact frontier of the correlated population at $\mathrm{CV}_L=1$ stays 3.6--3.9~kpc outside the homogeneous one.
The results of this section should therefore be read primarily as comparisons between populations at a common normalization.

\subsection{Reachability by relay}
\label{sec:membership}

The second question is global: is a civilization reached by relay from the Galactic network?
Following Paper~III, this is measured by the seeded relay-reachable fraction $g(r)$,
defined as the fraction of civilizations reached by time-respecting relay paths \citep{HolmeSaramaki2012} from the dense band of the disc. In this band, the density exceeds half its peak value. This is the seeded fraction $g_{\rm seed}$ of Paper~III. The out-component fraction $g_{\rm out}$ of Paper~III, based on the set of civilizations reachable from a given one, defines a different front.
The relay frontier is taken to be the radius at which $g=1/2$.

For the homogeneous population the frontier lies at 8.68~kpc.
The correlated log-normal populations move it outward by 1.4~kpc at $\mathrm{CV}_L=0.5$ and by 4.1~kpc at $\mathrm{CV}_L=1$ (Figure~\ref{fig:profile}(b)).
At the reference normalization, the seeded relay-reachable fraction of civilizations appearing at the Sun's Galactocentric radius correspondingly rises from 0.640 to 0.863 and 0.991.
As in Paper~III, $g$ counts civilizations by appearance, each once whatever its lifetime, and is not a fraction of the civilizations active at an epoch.

The lifetime-only population behaves differently.
Despite having the same spread in lifetime as the correlated population at $\mathrm{CV}_L=1$, its frontier remains essentially unchanged (8.62~kpc versus 8.68~kpc for the homogeneous case).
In this comparison, a spread in lifetime at a common range has little effect on the frontier position, whereas letting range grow with lifetime produces a substantial outward shift. Because the distribution of ranges also differs between the two populations, this shift is not an effect of the correlation alone (Section~\ref{sec:summary}).
The mean lifetime and its spread therefore do not by themselves determine reachability by relay.

In the reference model the first-contact and seeded-relay transitions occur at similar radii, within 0.3--0.7~kpc of each other for all populations.
These transitions measure different things: detection at one epoch and reachability by relay over the history. Their similar radii do not by themselves give the probability that a civilization able to detect another is also reached by relay.

Heterogeneity also broadens the frontier.
Following Paper~III, we define the width as $w=r(g=0.1)-r(g=0.9)$ and measure it in units of the stellar scale length $h_R=2.6$~kpc. The correlated populations widen the frontier from about 1.4 scale lengths in the homogeneous population (Paper~III) to 1.8 at $\mathrm{CV}_L=0.5$ and 2.4 at $\mathrm{CV}_L=1$.
The broadening is consistent with the following picture: civilizations with different lifetimes and ranges are reached out to different radii, so the measured profile averages transitions at different radii and becomes wider as the population becomes more heterogeneous.

\begin{table*}
\centering
\caption{
First-contact and relay-connectivity statistics for the reference Galactic model and the three GHZ models of Papers~II and III,
all normalized to $\eta(R_\odot)=1$.
$P_1(R_\odot)$ is the first-contact probability at the Galactocentric radius of the Sun, $R_\odot$, and $r_{1/2}$ the corresponding frontier ($P_1=1/2$).
For relay connectivity, $g(R_\odot)$ is the seeded relay-reachable fraction of the civilizations appearing at the Sun's Galactocentric radius (counted by appearance), $r_{50}$ the relay frontier ($g=1/2$),
and $g_{\rm tot}$ the relay-reachable fraction of the entire disc.
$P_1$ and $r_{1/2}$ are computed by quadrature.
The relay statistics are from 40 (reference) or 24 (GHZ) realizations, and parentheses give one-standard-deviation bootstrap errors over realizations ($10^3$ resamples) in units of the last quoted digit, rounded up.
}
\label{tab:ghz}
\small
\setlength{\tabcolsep}{4pt}
\begin{adjustbox}{max width=\textwidth}
\begin{tabular}{llccccc}
\hline
disc model & population & $P_1(R_\odot)$ & $r_{1/2}$ [kpc] & $g(R_\odot)$ & $r_{50}$ [kpc] & $g_{\rm tot}$\\
\hline
reference & homogeneous & $0.648$ & $9.25$ & $0.640(4)$ & $8.68(2)$ & $0.839(1)$\\
 & correlated, $\mathrm{CV}_L=0.5$ & $0.821$ & $10.58$ & $0.863(4)$ & $10.04(3)$ & $0.890(1)$\\
 & correlated, $\mathrm{CV}_L=1$ & $0.986$ & $13.11$ & $0.991(1)$ & $12.76(5)$ & $0.951(1)$\\
\hline
Inner & homogeneous & $0.641$ & $9.28$ & $0.610(8)$ & $8.58(3)$ & $0.775(2)$\\
 & correlated, $\mathrm{CV}_L=0.5$ & $0.803$ & $10.58$ & $0.834(5)$ & $9.98(5)$ & $0.852(1)$\\
 & correlated, $\mathrm{CV}_L=1$ & $0.971$ & $12.96$ & $0.980(3)$ & $12.73(6)$ & $0.942(1)$\\
\hline
Middle & homogeneous & $0.615$ & $9.93$ & $1.000^{\dagger}$ & $11.06(1)$ & $0.762(2)$\\
 & correlated, $\mathrm{CV}_L=0.5$ & $0.738$ & $11.41$ & $1.000^{\dagger}$ & $11.43(3)$ & $0.801(2)$\\
 & correlated, $\mathrm{CV}_L=1$ & $0.893$ & $13.83$ & $1.000^{\dagger}$ & $13.42(7)$ & $0.882(2)$\\
\hline
Outer & homogeneous & $0.814$ & $18.10$ & $0.952(3)$ & $18.26(2)$ & $0.982(1)$\\
 & correlated, $\mathrm{CV}_L=0.5$ & $0.976$ & $19.09$ & $0.996(1)$ & $19.35(3)$ & $0.993(1)$\\
 & correlated, $\mathrm{CV}_L=1$ & $1.000$ & $>20$ & $1.000$ & $>20$ & $1.000(1)$\\
\hline
\end{tabular}
\end{adjustbox}
\par\smallskip
{\footnotesize $^{\dagger}$ The Sun lies within the relay seed region, so $g(R_\odot)=1$ by construction; this is a property of the seeded fraction $g_{\rm seed}$, not of the Sun's own relay out-component.\par}
\end{table*}

\subsection{Who forwards relayed messages}
\label{sec:relayers}

Heterogeneity changes not only whether a Galactic relay network exists, but also which civilizations carry it.
Each recorded forwarding assignment links a recipient to the civilization that first delivered its message. This forwarding civilization is its parent in the earliest-arrival relay tree. Figure~\ref{fig:profile}(c) shows the fraction of these forwarding assignments made to the longest-lived twelfth of civilizations by appearance: the top two of the twenty-four lifetime classes.
Because of length-biasing, the same classes make up a larger share of the civilizations active at an epoch, 18 and 31~per cent for $\mathrm{CV}_L=0.5$ and 1.

In the correlated populations, this minority makes 86~per cent of all forwarding assignments at $\mathrm{CV}_L=0.5$ and 99~per cent at $\mathrm{CV}_L=1$.
The effect is strongest in the inner disc and weaker at the Sun's Galactocentric radius, where the corresponding fractions are 64 and 97~per cent, with bootstrap errors of about one per cent.
Lifetime alone also concentrates forwarding. In the lifetime-only population with $\mathrm{CV}_L=1$,
the longest-lived twelfth makes 62~per cent of all assignments and 38~per cent of those at the Sun's Galactocentric radius,
despite having little effect on the frontier position or reachable fraction.

Relay forwarding is therefore dominated by long-lived civilizations in these populations. The longest-lived twelfth by appearance accounts for at most a third of the civilizations active at an epoch, but makes most of the forwarding assignments.
The reason is that a long residual window (Section~\ref{sec:ladder}) gives more opportunities to forward a received message.
Long-lived civilizations therefore become preferred relays whether or not they also have unusually large communication ranges.
These are statistics of forwarding in the simulated earliest-arrival trees; they do not identify where a relayed message originated, since a long-lived civilization may forward a message first emitted by a short-lived one.

\subsection{Galactic Habitable Zone models}
\label{sec:ghz}

Paper~II showed that global connectivity can vary substantially between GHZ models even at the same local contactability.
Table~\ref{tab:ghz} compares the reference model with the representative Inner, Middle and Outer profiles adopted in Papers~II and III, which are motivated by \citet{Prantzos2008} and \citet{Gowanlock2011}, by \citet{Lineweaver2004}, and by \citet{Vukotic2016}, respectively. Their civilization surface densities peak at 2.2, 7.2 and 12.0~kpc, and all are normalized to $\eta(R_\odot)=1$.
Two caveats apply to the relay-network results.
In the Middle zone the Sun lies within the relay seed region, so $g(R_\odot)=1$ by construction.
In the Outer zone, some correlated-population frontiers reach or exceed the 20~kpc edge of the simulated disc.
The first-contact results do not depend on the seed region and provide the most robust comparison. However, the integral that gives them uses the same density truncated at 20~kpc, so in the Outer zone they are also affected by the disc edge.

Across the reference model and the three GHZ models, both the first-contact probability and the relay-reachable fraction $g_{\rm tot}$ vary substantially.
Only strong heterogeneity reduces this variation: at $\mathrm{CV}_L=1$ the model-to-model ranges of $P_1(R_\odot)$ and $g_{\rm tot}$ are approximately halved relative to the homogeneous case, whereas at $\mathrm{CV}_L=0.5$ the range of $P_1(R_\odot)$ does not narrow.
The first-contact frontier changes little between the reference, Inner and Middle models, whereas the Outer zone moves it far into the outer disc.

The main conclusion is that uncertainty in the distribution $P(L,d_{\max})$ becomes comparable to, and for strong heterogeneity larger than,
the uncertainty associated with the GHZ itself.


\section{Discussion}
\label{sec:discussion}

\subsection{What can be predicted without the full distribution}
\label{sec:summary}

\begin{table*}
\centering
\caption{What the mean lifetime determines: a homogeneous population and two populations with the same discretized log-normal lifetime distribution ($\mathrm{CV}_L=1$, 24 equiprobable values) and the same mean reachable area, one with a common detection range (lifetime-only) and one with range proportional to lifetime (correlated).
Block A: exact relations of the uniform planar model (Section~\ref{sec:counts}), evaluated with the realized $\mathcal C$ of the discretized populations; the continuous log-normal distribution would give $\mathcal C=3$.
Block B: threshold ratios at $\bar\chi=0.5$ (Table~\ref{tab:thresholds}).
Block C: the reference Galactic disc at $\bar\chi=1$ (Section~\ref{sec:galaxy}), compared at the common normalization $\eta(R_\odot)=1$, which for the correlated population exceeds its local reference bound; $w$ is the relay-frontier width and $h_R$ the stellar scale length, and the forwarding share is the fraction of forwarding assignments in the earliest-arrival relay trees made to the longest-lived twelfth of civilizations by appearance.
Parenthesized errors are as in Tables~\ref{tab:thresholds} and~\ref{tab:ghz}.}
\label{tab:summary}
\begin{adjustbox}{max width=\textwidth}
\begin{tabular}{lccc}
\hline
 & homogeneous & lifetime-only & correlated\\
\hline
\multicolumn{4}{l}{\emph{A. Uniform planar model, exact relations}}\\
$\mathcal C$ & 0 & 0 & 2.10\\
$\langle k\rangle_{\rm lis}/\eta$ & 2 & 2 & 4.10\\
$\langle k\rangle_{\rm obs}/\eta$ & 1 & 1 & 3.10\\
$(\langle k\rangle_{\rm aud}+\langle k\rangle_{\mut})/\eta$ & 4 & 4 & 8.20\\
local reference bound, $\eta(R_\odot)\le$ & 2.75 & 2.75 & 0.89\\
\hline
\multicolumn{4}{l}{\emph{B. Threshold ratio $\eta_{\rm c}/\eta_{\rm c}^{\rm hom}$, $\bar\chi=0.5$}}\\
audibility & 1 & 0.911(11) & 0.197(6)\\
listening & 1 & 0.890(13) & 0.363(11)\\
relay & 1 & 0.911(13) & 0.364(5)\\
mutual listening & 1 & 0.742(9) & 0.369(8)\\
\hline
\multicolumn{4}{l}{\emph{C. Reference Galactic disc, $\bar\chi=1$, $\eta(R_\odot)=1$}}\\
$P_1(R_\odot)$ & 0.648 & 0.648 & 0.986\\
$r_{1/2}$ [kpc] & 9.25 & 9.25 & 13.11\\
$g(R_\odot)$ & 0.640(4) & 0.623(5) & 0.991(1)\\
$r_{50}$ [kpc] & 8.68(2) & 8.62(3) & 12.76(5)\\
$w/h_R$ & 1.40(1) & 1.56(2) & 2.41(9)\\
forwarding share of the longest-lived twelfth & -- & 62\% & 99\%\\
\hline
\end{tabular}
\end{adjustbox}
\end{table*}

Table~\ref{tab:summary} collects the results of Sections~\ref{sec:ladder}--\ref{sec:galaxy} for two populations with the same discretized log-normal lifetime distribution ($\mathrm{CV}_L=1$) and the same mean reachable area. In the lifetime-only population, every civilization has the same detection range. In the correlated population, range is proportional to lifetime.
The range distributions therefore also differ, so this comparison does not isolate the effect of correlation.

The first block follows from the exact relations of Section~\ref{sec:counts}.
For the lifetime-only population $\mathcal C=0$, and the listening count, the single-epoch observational count, the sum of the audibility and mutual-listening counts and the local reference bound are exactly those of the homogeneous population. For the correlated population, $\mathcal C=2.10$ multiplies the single-epoch count by 3.1 and tightens the bound to 0.89.

The other two blocks show what these quantities do not determine.
The lifetime-only population has the same listening and observational counts as the homogeneous one. Yet its thresholds are 9--11~per cent lower for audibility, listening and relay, and 26~per cent lower for mutual listening. Its relay frontier stays essentially in place (8.62 rather than 8.68~kpc) but widens from 1.40 to 1.56 scale lengths. The longest-lived twelfth of its civilizations makes 62~per cent of the forwarding assignments.
In the correlated population every threshold falls by 63--80~per cent, the relay frontier moves outward by 4.1~kpc, and the same twelfth makes 99~per cent of the assignments.

We can therefore predict the quantities in the first block from $\eta$ and $\mathcal C$ without knowing the full lifetime distribution. Connectivity and the distribution of relay forwarding assignments require further population information.

\subsection{Can $P(L)$ be constrained at all?}
\label{sec:constrain}

For the correlated model $d_{\max}=\chi cL$, the mean, $\mathrm{CV}_L$ and the skewness of $P(L)$ determine abundance, contactability and the count coefficient $\mathcal C$.
None of these lifetime-distribution quantities has been measured for communicating civilizations. It is therefore natural to ask whether introducing $P(L)$ merely replaces one unknown parameter with an unknown function.

One useful example is the work of \citet{Tsumura2020}, who found a log-normal distribution for the magnitudes of terrestrial mass extinctions. In that model, one such event is drawn independently in each fixed interval. The survival probability therefore decays exponentially with elapsed time.
The relevance of that work here is methodological rather than empirical:
it shows how a survival distribution can be estimated from a model of observed hazards.
It should not be interpreted as evidence that civilization lifetimes are exponential,
and the exponential and log-normal distributions considered here are intended only as benchmarks.
More generally, any empirical programme aimed at constraining $P(L)$ should target the quantities that enter the theory.
The key parameters are the mean lifetime, $\mathrm{CV}_L$ and the skewness,
because, when range grows in proportion to lifetime, together they determine the first three moments that control abundance, contactability, and contact counts.

\subsection{Implications for search strategy}

Three consequences follow for observational programmes.
First, a non-detection constrains $\eta(1+\mathcal C)$ rather than $\eta$ alone.
In the exponential benchmark with range proportional to lifetime, the local reference bound of Equation~(\ref{eq:bound}) falls from $\eta(R_\odot)\le 2.75$ to $\eta(R_\odot)\le 0.92$.

Paper~III identifies a local reference window, $\eta_{\rm c}\le\eta(R_\odot)\le2.75$. Within this window, the uniform-model connectivity criterion and the ideal-survey bound can both be satisfied. This establishes that the two conditions are consistent. Connectivity of the structured Galactic disc remains a separate question (Section~\ref{sec:galaxy}).
For the correlated log-normal populations, both ends of this reference window move down, because the bound and the thresholds at $\bar\chi=0.5$ (Table~\ref{tab:thresholds}) fall by comparable factors.
At $\mathrm{CV}_L=1$, the bound falls by a factor 0.32, to $\eta(R_\odot)\le0.89$, and the relay threshold by a factor 0.36. The relay window therefore narrows from 1.30--2.75 in the homogeneous case to 0.47--0.89 but stays open. The audibility threshold falls by a factor 0.20, so the ratio of the bound to the audibility threshold rises from 2.8 to 4.6, although the window itself narrows.

The same bound also caps the lifetime-integrated listening count.
With $\eta(R_\odot)\le2.75/(1+\mathcal C)$, Equation~(\ref{eq:klis}) gives $\langle k\rangle_{\rm lis}\le2.75\,(2+\mathcal C)/(1+\mathcal C)$. This upper limit falls from 5.5 in the homogeneous population (Paper~III) to 3.7 at $\mathcal C=2$. In this positively correlated case, heterogeneity raises the listening count at fixed $\eta$, but lowers its allowed upper limit under the same reference constraint.

Second, the sum rule of Equation~(\ref{eq:sumrule}) implies that, at fixed $\eta$ and $\mathcal C$, an increase in either the audibility or mutual-listening count is matched by an equal decrease in the other.
Earth's own technosignatures have detection ranges that differ by many orders of magnitude \citep{Sheikh2025}. If other civilizations also have widely varying communication ranges, this spread can favour one-way detections over reciprocal contact.

Third, relay forwarding can become dominated by a small minority of civilizations. In the correlated populations of Section~\ref{sec:relayers},
the longest-lived twelfth of civilizations by appearance makes 86--99~per cent of the forwarding assignments in the simulated earliest-arrival relay trees. Long-lived civilizations are therefore over-represented among those that first deliver the message to a newly reached civilization.
This is a selection effect in total communicative lifetime, not in the age at which a civilization forwards. It is related to, but distinct from, the selection towards older civilizations that \citet{Kipping2020} found for first contact.
This statistic identifies the civilization that forwards a message, not the original source of the message.
In the examples studied, range mainly determines where the Galaxy is connected, whereas lifetime mainly determines which civilizations do the connecting.

\subsection{Limitations}
\label{sec:limitations}

Several assumptions could modify the results if relaxed.
First, $d_{\max}$ is treated as a property of the transmitting civilization under a common receiver sensitivity.
Section~\ref{sec:bothsides} showed that the listening count and the sum rule remain valid in the receiver-dependent extension, and that the single-epoch count then also depends on the sensitivity of the observing civilization.
The corresponding connectivity thresholds, however, have not been measured.

Second, civilization properties are assumed independent of position and epoch.
The model therefore excludes processes that correlate neighbouring civilizations, such as colonization and settlement fronts \citep{NewmanSagan1981,CarrollNellenback2019}
or large-scale catastrophic events \citep{CirkovicVukotic2008,PiranJimenez2014}.
It also treats $P(L,d_{\max})$ as fixed, so contact does not change lifetimes or ranges.
In a homogeneous mean-field model in which contacts extend both, \citet{Panov2017} found bistability and hysteresis in the number of civilizations as the appearance rate varies.
With such feedback, the lifetime and range distributions would depend on contact history and would have to be determined together with the network.

Third, the thresholds are measured only at $\bar\chi=0.5$, while the Galactic calculations use $\bar\chi=1$.
The threshold ratios reported here may therefore retain some dependence on reach ratio.

Fourth, the undirected extrapolation fixes the correlation-length exponent at the value used in Paper~III, because the available box sizes do not allow an independent fit. The directed thresholds are located without resolving the dynamic exponent; its bracket, taken from Paper~III, sets their uncertainty.
The present measurements therefore cannot determine whether heterogeneity alters the universality class.

Finally, the Galactic-disc calculations use one set of 40 realizations (reference model) or 24 (GHZ comparison) per configuration.
The bootstrap errors of Table~\ref{tab:ghz} are sampling errors of those sets and do not include the model uncertainties of the disc of Paper~II.
The homogeneous population uses the Galactic model of Paper~III, so agreement with that paper checks the implementation. The relay frontier lies at 8.68~kpc here and 8.70~kpc in Paper~III. Its width is 3.64~kpc in both, and the number of coexisting civilizations agrees to 1~per cent.


\section{Conclusions}
\label{sec:conclusions}

This paper asked which properties of contact and network connectivity the mean communicative lifetime determines, and which predictions require more information about the population.
The answer has three tiers.
At a given appearance rate, the mean lifetime alone fixes the steady-state abundance.
In the uniform planar model with a common receiver sensitivity, two quantities are sufficient for the next group of predictions: the contactability and the normalized covariance $\mathcal C = \mathrm{Cov}(L,d_{\max}^{2}) / (\langle L\rangle \langle d_{\max}^{2}\rangle)$. They determine the lifetime-integrated listening count, the single-epoch observational count, the sum of the audibility and mutual-listening counts, and the rescaled local reference bound. These relations hold for any distribution for which the required moments are finite. For $\mathcal C=0$, which holds in particular when lifetime and range are independent, these quantities obey the same relations to the contactability as in the homogeneous spacetime model of Paper~III.
The percolation thresholds of all four relations, the individual audibility and mutual-listening counts, the probability that a detected civilization is still active, the Galactic frontiers and the civilizations that forward relayed messages require further information about the distribution.

Two further results follow.
First, for the exponential benchmark with range proportional to lifetime, $\mathcal C=2$ exactly.
The lifetime-integrated listening count, and the total of the audibility and mutual-listening counts, double; the single-epoch count triples; and the local reference bound on contactability tightens by a factor of three.
Second, a common communication range is a special case of independence, so the lifetime-integrated listening count and the single-epoch observational count are unaffected by the spread of $L$.
All four counts remain unchanged only if, in addition, $\chi_{\min}\le1$, a condition that the planetary-radar benchmark at the reference lifetime of Paper~II violates. The thresholds, however, shift (Table~\ref{tab:summary}).
Whether real populations lie closer to that limit or to the correlated one is not known.

The correlated log-normal populations studied here produce large changes. They lower all network thresholds, shift the Galactic frontiers outward, broaden the relay frontier, and raise both the first-contact probability and the seeded relay-reachable fraction at the Sun's Galactocentric radius.
When the spread is large, they also reduce the differences between the Galactic disc models considered here.
In that regime, uncertainty in $P(L,d_{\max})$ becomes comparable to, or larger than, uncertainty associated with the GHZ itself.

The principal remaining questions concern the form of $P(L,d_{\max})$, heterogeneous receiver sensitivities,
spatially correlated civilization properties, feedback from contact on lifetimes and ranges, and the universality class of the heterogeneous transition.

The central lesson is simple.
At a specified appearance rate, a perfect measurement of the mean communicative lifetime would fix the steady-state abundance
and still leave the connectivity of the Galaxy undetermined: the Drake equation is not merely imprecise about connectivity but silent about it.
A single effective lifetime is therefore not enough, in general, to describe both the contact counts and the network thresholds.
If the question is whether the Galaxy is connected, the crucial quantity is not the mean lifetime alone
but the distribution from which lifetimes and communication ranges are drawn.

\appendix

\section{Numerical methods}
\label{app:methods}

\subsection{Generation and the order parameter}
Civilizations are generated as a Poisson process in a box whose spatial side $B$ is measured in units of $\sqrt{\langle d_{\max}^{2}\rangle}$. The undirected boxes have duration $3B\langle L\rangle$; the directed histories are specified below. Each civilization draws a type from $P(L,d_{\max})$.
For computational efficiency, we discretize the continuous families (log-normal and gamma) into 24 equiprobable types. We divide the unit interval of cumulative probability into 24 equal bins and assign each type the conditional mean within its bin. We then rescale the type values linearly so that the mean and CV take exactly their target values.
The two-point families use their two values directly. The symmetric family has equal weights. The asymmetric families have weights 0.25 and 0.75, or 0.90 and 0.10, with the minority below or above the mean, respectively.
This approximation shortens the upper tail, and the shortfall grows with CV. For the log-normal population at $\mathrm{CV}_L=0.5$, the realized values are $\gamma_1=1.24$ and $\mathcal C=0.524$, compared with 1.625 and 0.5625 for the continuous distribution. At $\mathrm{CV}_L=1$, the realized values are $\gamma_1=2.19$ and $\mathcal C=2.10$, compared with 4.000 and 3.000.
The thresholds reported therefore refer to these discretized populations.
Because the discretization changes the moments on which the thresholds depend, the corresponding continuous distributions may yield quantitatively different thresholds, and the direction of the difference is not established for every relation.
The shape comparison of Section~\ref{sec:shape} uses these five families at $\mathrm{CV}=0.5$.

For the undirected networks the box is periodic in all three directions, and the order parameter is the probability that a cluster wraps around the box \citep{NewmanZiff2000}.
Each undirected threshold uses nine values of $\eta$ spanning $0.80$--$1.22$ times a coarse estimate, each from 60 independent realizations, at box sizes $B=10$, 13, 16 and 20.
For the directed networks the box is periodic in space and open in time, with a history $T=1500\langle L\rangle$.
The observable is the reachable set of the first generation. Every civilization that appears at $t<L_{\max}$, where $L_{\max}$ is the longest lifetime in the population, is a seed. The set grows along listening links or, for relay, along chains propagated by earliest arrival under the residual-window and range conditions of Section~\ref{sec:ladder}.
The latest time the set reaches is recorded in each realization.

\subsection{Threshold estimation and finite-size extrapolation}
\label{app:directed}

We obtain the undirected thresholds by maximum-likelihood fits of the full order-parameter curve to the probit form \citep{Finney1971} $\Pi(\eta) = \Phi \!\left[ (\eta-\eta_c)/\sigma_\eta \right]$. Here $\Pi$ is the wrapping probability and $\Phi$ is the cumulative distribution function of the standard normal distribution. The fit gives both the threshold $\eta_c$ and the transition width $\sigma_\eta$.
Uncertainties are estimated by a parametric bootstrap \citep{EfronTibshirani1993},
resampling each grid point $i$ from $\mathrm{Binomial}(n_i,\Pi_i)$, where $n_i$ is the number of realizations at that density and $\Pi_i$ the observed wrapping fraction, and repeating the fit at least $10^3$ times.

Finite-size thresholds are extrapolated using $\eta_c(B) = \eta_c(\infty) + A\,B^{-1/\nu}$,
with $A$ a fitted amplitude and $\nu$ the correlation-length exponent, for which the three-dimensional isotropic value $1/\nu=1.1410$ \citep{Wang2013} is adopted, as in Paper~III.
A second bootstrap over the extrapolated points gives the error on the infinite-size limit.
Quoted uncertainties are inflated by the square root of the reduced chi-squared when the fit is poorer than expected.

This adopted exponent and fixed-aspect-ratio extrapolation are used only for the undirected networks.
At a fixed temporal aspect ratio, the relay sequence does not converge: the apparent threshold is not monotonic in box size, and lengthening the history at fixed box size raises it further (Paper~III).
The directed thresholds are therefore located from the survival time of the reachable set, following Paper~III.
For each density the median over 200 realizations of the latest time reached, $t_{50}(\eta,B)$, is recorded at box sides $B=16$ and 32.
At the transition, $t_{50}\propto B^{z}$, where $z$ is the dynamic exponent, up to a logarithmic factor from the $O(B^2)$ seeds. For the comparison of $B=16$ and 32, we adopt the approximate finite-size correction of Paper~III. The effective exponent $Z=\ln[t_{50}(32)/t_{50}(16)]/\ln2$ therefore satisfies $Z\simeq z+0.29$ at the transition.
Below the transition individual clusters have a finite characteristic lifetime, although the latest time reached from the full seed set can retain a weak, logarithmic dependence on $B$; above it the set survives for a time that grows much faster with $B$.
We measure $Z(\eta)$ at eight densities spanning $\pm7$~per cent. If this grid does not bracket the crossing, we use a second, shifted grid. We smooth $Z(\eta)$ by isotonic regression \citep{Robertson1988}, using only points whose $B=32$ median is not censored at $T$, and place the threshold where $Z=z+0.29$.

Following Paper~III, we bracket $z$ rather than assume a single value. For relay, we use $1.70\le z\le2.00$. For listening, we use the two values $z=1$ and $z=2$.

Here the reported threshold is the mean of the two crossing densities at the ends of the bracket. Its uncertainty combines half their difference, half the grid spacing, and the sampling error of the medians. We estimate the last contribution from the scatter of $Z$ about its isotonic fit: the rms scatter over all scans is 0.03, which we increase to 0.05 to allow for scatter absorbed by the fit.
No universality class is assumed.
At the located thresholds, the local slopes $\mathrm{d}\ln t_{50}/\mathrm{d}\ln B$ over $B=11$--32 are 1.3--1.8 for the homogeneous and lifetime-only ($\mathrm{CV}_L=1$) relay populations, and 1.85--1.97 for the correlated population. However, changing $\eta$ by 1--2~per cent near the transition moves $Z$ by an amount comparable to the spread of these slopes. These measurements therefore cannot resolve whether $z$ depends on the population, so we retain the brackets of Paper~III for all populations.

\subsection{Galactic-disc runs}
\label{app:disc}

Figure~\ref{fig:profile} and the Galactic results of Section~\ref{sec:galaxy} use the structured disc of Papers~II and III rather than a periodic box.
Civilization appearances follow the rate density $\lambda(r)=n(r)/\langle L\rangle$. Their positions are drawn with radial density proportional to $2\pi r\,n(r)$ over $0\le r\le20$~kpc, and their appearance times are uniform over $0\le t\le T$. Boundaries are open in space and time.
The surface density of coexisting civilizations follows Paper~II: $n(r)\propto\zeta(r)\Sigma_*(r)$. The stellar surface density $\Sigma_*(r)$ is an exponential disc with scale length 2.6~kpc \citep{BlandHawthornGerhard2016}. The habitability factor $\zeta(r)$ follows the factorized formalism of \citet{Lineweaver2004} and includes a metallicity gradient of $-0.06$~dex~kpc$^{-1}$ \citep{Luck2011,Genovali2014}, a supernova-sterilization term and a formation-time term \citep{Chiappini1997,Lineweaver2004}. The three GHZ variants differ only in the supernova coefficient.
The reference model adopts a uniform habitability factor and is normalized by $\eta(R_\odot)=1$ at $R_\odot=8.178$~kpc \citep{GravityCollaboration2019}, the value that Papers~II and III round to 8.2~kpc,
with $c\langle L\rangle=1.86$ kpc and $\bar\chi=1$.

The seeded relay-reachable fraction $g(r)$ is measured by seeding the network within the dense band of the disc,
defined as the region where the density exceeds half its peak value, and recording the fraction of civilizations reachable by relay paths.
Each civilization appearing in the measured part of the history counts once, whatever its lifetime, so $g$ is a fraction over appearances and not over the civilizations active at an epoch.
Paper~III instead seeds from within one detection range of the dense edge. In the reference disc, the two prescriptions differ by 0.007~kpc in $r_{50}$ and 0.015~kpc in width, so they give practically identical frontier measurements.

Unless otherwise stated, each configuration uses 40 realizations, 80 radial bins, and a history length of $T=240\langle L\rangle$. As in Paper~III, civilizations near either end of the history are excluded from the measurement; here the excluded interval is $6\langle L\rangle$ at each end.
Paper~III shows that, with the temporal boundaries excluded, the relay-connected profiles for $T=48$, 160 and $240\langle L\rangle$ overlap, so the front converges well before $T=240\langle L\rangle$.
The most heterogeneous population is the correlated one at $\mathrm{CV}_L=1$, whose longest lifetime is $4.7\langle L\rangle$. Doubling or quadrupling its buffer to 12 or $24\langle L\rangle$ changes $r_{50}$ by at most 0.003~kpc and the width by less than 0.07~kpc. Both changes lie within the sampling errors.
Sampling errors are the standard deviations of a bootstrap over realizations with $10^3$ resamples.
The GHZ comparison of Section~\ref{sec:ghz} uses 24 realizations per model.
Population distributions are discretized as described above.

For Figure~\ref{fig:profile}(c), each recorded forwarding assignment links a recipient to the civilization that first delivered its message.
The forwarding share is the fraction of these assignments made to the longest-lived twelfth of the population by appearance.

The first-contact probability of Section~\ref{sec:galaxy} is obtained directly from $\langle k\rangle_{\rm obs}(r)= \mathbb{E} \!\left[ \frac{L}{\langle L\rangle} \int_{|\mathbf{x}'-\mathbf{x}|<d_{\max}} n(\mathbf{x}') \,\mathrm d^2x' \right]$, evaluated by quadrature for each population type, with the density truncated at $r=20$~kpc as in the simulations.

\subsection{Validation, and the box-set systematic}
\label{app:validation}

Four checks validate the measurements of Section~\ref{sec:thresholds}.
First, for synthetic data with a known threshold,
the probit fit is unbiased and the bootstrap uncertainty agrees with the scatter of independent realizations.

Second, the code was written independently of that of Paper~III. Applied to a homogeneous population at $\bar\chi=0.5$, it gives undirected thresholds consistent with Paper~III: $0.9718\pm0.0083$ here versus $0.968\pm0.003$ for audibility, and $2.0278\pm0.0166$ here versus $2.035\pm0.007$ for mutual listening.
Its directed thresholds, $1.193\pm0.019$ for listening and $1.303\pm0.016$ for relay, agree with the values that Paper~III obtains with the same survival-time criterion and adopted exponent ranges, $1.197\pm0.026$ and $1.300\pm0.020$.

Third, the survival-time criterion recovers two independent continuum-percolation benchmarks to within 1--1.5~per cent at $\bar\chi\to0$, where the light-travel delay vanishes. The first is the causal relay threshold of static nodes \citep{HyytiaOtt2013}, which is $1.515$ in the present normalization. Our criterion gives $1.529\pm0.013$; Paper~III obtains $1.521\pm0.008$. The second is the undirected aligned-cylinder threshold \citep{Hyytia2012}, $1.3248$. The listening relation reduces to this model in the same limit. With $z=1$, the value for an isotropic transition, our criterion gives $1.343\pm0.010$.
The present implementation therefore places the directed thresholds 1--1.5~per cent above these benchmarks at $\bar\chi\to0$. At $\bar\chi=0.5$, it agrees with Paper~III to better than 0.5~per cent. An offset of this kind is mainly associated with the estimator and is expected to cancel largely, though not necessarily completely, in the ratios of Section~\ref{sec:thresholds}. However, the populations differ in their upper tails, their longest lifetimes and their numbers of first-generation seeds. Calibration on the homogeneous population cannot show that the offset is the same for all populations.
Differences of a few per cent between ratios therefore cannot be distinguished from estimator uncertainty.

Fourth, repeating the undirected extrapolation with different box sets changes the inferred thresholds by only 0.7--2.0~per cent.
A systematic uncertainty floor of approximately 1.5~per cent is therefore adopted for the absolute undirected thresholds.
This systematic is expected to be largely common to ratios formed within a common procedure, and all ratios quoted in Section~\ref{sec:thresholds} are of that kind, subject to the same caveat.
The fitted transition widths of the undirected runs decrease monotonically with box size, indicating genuine transitions rather than finite-size crossovers.

\section*{Declaration of competing interest}
The author declares that he has no known competing financial interests or personal relationships
that could have appeared to influence the work reported in this paper.

\section*{Data availability}
The code and data supporting this study are available from the author upon reasonable request.

\section*{Declaration of generative AI and AI-assisted technologies in the manuscript preparation process}
The author used Claude (Anthropic), a large language model, to assist with the development of the manuscript, including the drafting and revision of text, improvement of English expression, refinement of argument structure and preparation of figures, and to implement and run parts of the numerical analysis, including the measurement of the directed percolation thresholds and the bootstrap estimates of the Galactic-disc uncertainties. The author also used Microsoft 365 Copilot (Microsoft Corporation) and ChatGPT (OpenAI), large language models, to obtain a critical review of the manuscript, to perform independent checks of the results, and to assist with drafting the passages revised in response to that review. ChatGPT was also used to assist with writing the plotting code for the graphical abstract, which was drawn from the results reported in this paper. All content generated with AI assistance was critically reviewed, edited, and verified by the author. The author assumes full responsibility for the content of the manuscript, including its analyses, interpretations, and conclusions.

\bibliographystyle{elsarticle-num-names}
\bibliography{GCNT4}

@misc{paper1,
  author        = {Tsumura, Kohji},
  title         = "{Contactability and Connectivity in Galactic Civilization Networks: A Network-Theoretic Framework for SETI}",
  howpublished  = {Zenodo},
  month         = oct,
  year          = 2026,
  doi           = {10.5281/zenodo.23190278},
}

@article{paper2,
    author = {Tsumura, Kohji},
    title = {The contact frontier in Galactic civilization networks: radial structure and the Galactic habitable zone},
    journal = {Monthly Notices of the Royal Astronomical Society},
    volume = {553},
    number = {2},
    pages = {stag2021},
    year = {2026},
    month = {12},
    issn = {0035-8711},
    doi = {10.1093/mnras/stag2021}
}

@misc{paper3,
      title={Spacetime contactability in Galactic civilization networks: Contact counts and percolation}, 
      author={Kohji Tsumura},
      year={2026},
      eprint={2611.12923},
      archivePrefix={arXiv},
      primaryClass={astro-ph.IM},
}

@Article{Tsumura2020,
author={Tsumura, Kohji},
title="{Estimating survival probability using the terrestrial extinction history for the search for extraterrestrial life}",
journal={Scientific Reports},
year={2020},
month={Jul},
day={30},
volume={10},
number={1},
pages={12795},
issn={2045-2322},
doi={10.1038/s41598-020-69724-2},
}

@article{Cirkovic2004,
author = {Milan M. \'{C}irkovi\'{c}},
title ="{The Temporal Aspect of the Drake Equation and SETI}",
journal = {Astrobiology},
volume = {4},
number = {2},
pages = {225-231},
year = {2004},
doi = {10.1089/153110704323175160},
}

@article{Prantzos2020,
    author = {Prantzos, N},
    title = "{A probabilistic analysis of the Fermi paradox in terms of the Drake formula: the role of the L factor}",
    journal = {Monthly Notices of the Royal Astronomical Society},
    volume = {493},
    number = {3},
    pages = {3464-3472},
    year = {2020},
    month = {04},
    issn = {0035-8711},
    doi = {10.1093/mnras/staa512},
}

@INCOLLECTION{Drake1965,
       author = {{Drake}, Frank D.},
        title = "{The Radio Search for Intelligent Extraterrestrial Life}",
    booktitle = {Current Aspects of Exobiology},
    publisher = {Pergamon Press},
      address = {Oxford},
         year = 1965,
       editor = {{Mamikunian}, Gregg and {Briggs}, Michael H.},
        pages = {323-345},
       adsurl = {https://ui.adsabs.harvard.edu/abs/1965cae..book..323D}
}

@article{Maccone2010,
title = "{The Statistical Drake Equation}",
journal = {Acta Astronautica},
volume = {67},
number = {11},
pages = {1366-1383},
year = {2010},
issn = {0094-5765},
doi = {10.1016/j.actaastro.2010.05.003},
author = {Claudio Maccone}
}

@article{Glade2012, 
title="{A stochastic process approach of the Drake equation parameters}", 
volume={11}, 
DOI={10.1017/S1473550411000413}, 
number={2}, 
journal={International Journal of Astrobiology}, 
author={Glade, Nicolas and Ballet, Pascal and Bastien, Olivier}, 
year={2012}, 
pages={103-108}
}

@article{Smith2009, 
title="{Broadcasting but not receiving: density dependence considerations for SETI signals}", 
volume={8}, 
DOI={10.1017/S1473550409990097}, 
number={2}, 
journal={International Journal of Astrobiology}, 
author={Smith, Reginald D.}, 
year={2009}, 
pages={101-105}
}

@Article{Grimaldi2017,
author={Grimaldi, Claudio},
title="{Signal coverage approach to the detection probability of hypothetical extraterrestrial emitters in the Milky Way}",
journal={Scientific Reports},
year={2017},
month={Apr},
day={12},
volume={7},
number={1},
pages={46273},
issn={2045-2322},
doi={10.1038/srep46273},
}

@article{Balbi2018,
author = {Amedeo Balbi},
title ="{The Impact of the Temporal Distribution of Communicating Civilizations on Their Detectability}",
journal = {Astrobiology},
volume = {18},
number = {1},
pages = {54-58},
year = {2018},
doi = {10.1089/ast.2017.1652},
}

@book{LastPenrose2017, 
place={Cambridge}, 
series={Institute of Mathematical Statistics Textbooks}, 
title="{Lectures on the Poisson Process}", 
publisher={Cambridge University Press}, 
author={Last, G{\"u}nter and Penrose, Mathew}, 
year={2017}, 
collection={Institute of Mathematical Statistics Textbooks}
}

@book{Finney1971,
  author    = {Finney, D. J.},
  title     = "{Probit Analysis}",
  edition   = {3rd},
  publisher = {Cambridge University Press},
  address   = {Cambridge},
  year      = {1971}
}

@book{EfronTibshirani1993,
  author    = {Efron, Bradley and Tibshirani, Robert J.},
  title     = "{An Introduction to the Bootstrap}",
  series    = {Monographs on Statistics and Applied Probability},
  volume    = {57},
  publisher = {Chapman and Hall},
  address   = {New York},
  year      = {1993}
}

@article{Cohen2000,
  title = "{Resilience of the Internet to Random Breakdowns}",
  author = {Cohen, Reuven and Erez, Keren and {ben-Avraham}, Daniel and Havlin, Shlomo},
  journal = {Physical Review Letters},
  volume = {85},
  issue = {21},
  pages = {4626--4628},
  numpages = {0},
  year = {2000},
  month = {Nov},
  publisher = {American Physical Society},
  doi = {10.1103/PhysRevLett.85.4626},
}

@article{Callaway2000,
  title = "{Network Robustness and Fragility: Percolation on Random Graphs}",
  author = {Callaway, Duncan S. and Newman, M. E. J. and Strogatz, Steven H. and Watts, Duncan J.},
  journal = {Physical Review Letters},
  volume = {85},
  issue = {25},
  pages = {5468--5471},
  numpages = {0},
  year = {2000},
  month = {Dec},
  publisher = {American Physical Society},
  doi = {10.1103/PhysRevLett.85.5468},
}

@article{NewmanSagan1981,
title = "{Galactic civilizations: Population dynamics and interstellar diffusion}",
journal = {Icarus},
volume = {46},
number = {3},
pages = {293-327},
year = {1981},
issn = {0019-1035},
doi = {10.1016/0019-1035(81)90135-4},
author = {William I. Newman and Carl Sagan}
}

@article{CarrollNellenback2019,
doi = {10.3847/1538-3881/ab31a3},
year = {2019},
month = {aug},
publisher = {The American Astronomical Society},
volume = {158},
number = {3},
pages = {117},
author = {Carroll-Nellenback, Jonathan and Frank, Adam and Wright, Jason and Scharf, Caleb},
title = "{The Fermi Paradox and the Aurora Effect: Exo-civilization Settlement, Expansion, and Steady States}",
journal = {The Astronomical Journal}
}

@Article{CirkovicVukotic2008,
author={{\'{C}}irkovi{\'{c}}, Milan M.
and Vukoti{\'{c}}, Branislav},
title="{Astrobiological Phase Transition: Towards Resolution of Fermi's Paradox}",
journal={Origins of Life and Evolution of Biospheres},
year={2008},
month={Dec},
day={01},
volume={38},
number={6},
pages={535-547},
issn={1573-0875},
doi={10.1007/s11084-008-9149-y},
}

@article{PiranJimenez2014,
  title = "{Possible Role of Gamma Ray Bursts on Life Extinction in the Universe}",
  author = {Piran, Tsvi and Jimenez, Raul},
  journal = {Physical Review Letters},
  volume = {113},
  issue = {23},
  pages = {231102},
  numpages = {6},
  year = {2014},
  month = {Dec},
  publisher = {American Physical Society},
  doi = {10.1103/PhysRevLett.113.231102},
}

@ARTICLE{Hyytia2012,
  author={Hyyti\"{a}, Esa and Virtamo, Jorma and Lassila, Pasi and Ott, J\"{o}rg},
  journal={IEEE Communications Letters}, 
  title="{Continuum Percolation Threshold for Permeable Aligned Cylinders and Opportunistic Networking}", 
  year={2012},
  volume={16},
  number={7},
  pages={1064-1067},
  doi={10.1109/LCOMM.2012.051512.120497}}

@INPROCEEDINGS{HyytiaOtt2013,
  author={Hyyti\"{a}, Esa and Ott, J\"{o}rg},
  booktitle={2013 Proceedings IEEE INFOCOM}, 
  title="{Criticality of large delay tolerant networks via directed continuum percolation in space-time}", 
  year={2013},
  volume={},
  number={},
  pages={320-324},
  doi={10.1109/INFCOM.2013.6566787}}

@article{Kipping2020, 
title="{Contact inequality: first contact will likely be with an older civilization}", 
volume={19}, 
DOI={10.1017/S1473550420000208}, 
number={6}, 
journal={International Journal of Astrobiology}, 
author={Kipping, David and Frank, Adam and Scharf, Caleb}, 
year={2020}, 
pages={430-437}}

@article{BalbiCirkovic2021,
doi = {10.3847/1538-3881/abec48},
year = {2021},
month = {apr},
publisher = {The American Astronomical Society},
volume = {161},
number = {5},
pages = {222},
author = {Balbi, Amedeo and \'{C}irkovi\'{c}, Milan M.},
title = "{Longevity Is the Key Factor in the Search for Technosignatures}",
journal = {The Astronomical Journal}
}

@article{BalbiGrimaldi2024,
doi = {10.3847/1538-3881/ad217d},
year = {2024},
month = {feb},
publisher = {The American Astronomical Society},
volume = {167},
number = {3},
pages = {119},
author = {Balbi, Amedeo and Grimaldi, Claudio},
title = "{Technosignatures Longevity and Lindy's Law}",
journal = {The Astronomical Journal}
}

@article{Sheikh2025,
doi = {10.3847/1538-3881/ada3c7},
year = {2025},
month = {feb},
publisher = {The American Astronomical Society},
volume = {169},
number = {2},
pages = {118},
author = {Sheikh, Sofia Z. and Huston, Macy J. and Fan, Pinchen and Wright, Jason T. and Beatty, Thomas and Martini, Connor and Kopparapu, Ravi and Frank, Adam},
title = "{Earth Detecting Earth: At What Distance Could Earth's Constellation of Technosignatures Be Detected with Present-day Technology?}",
journal = {The Astronomical Journal}
}

@article{Grimaldi2018,
doi = {10.1088/1538-3873/aaac6a},
year = {2018},
month = {mar},
publisher = {The Astronomical Society of the Pacific},
volume = {130},
number = {987},
pages = {054101},
author = {Grimaldi, Claudio and Marcy, Geoffrey W. and Tellis, Nathaniel K. and Drake, Frank},
title = "{Area Coverage of Expanding E.T. Signals in the Galaxy: SETI and Drake's N}",
journal = {Publications of the Astronomical Society of the Pacific},
}

@book{MeesterRoy1996, 
place={Cambridge}, 
series={Cambridge Tracts in Mathematics}, 
volume = {119},
title="{Continuum Percolation}", 
publisher={Cambridge University Press}, 
author={Meester, Ronald and Roy, Rahul}, 
year={1996}, 
collection={Cambridge Tracts in Mathematics},
doi = {10.1017/CBO9780511895357}
}

@book{Penrose2003,
    author = {Penrose, Mathew},
    title = "{Random Geometric Graphs}",
    publisher = {Oxford University Press},
    year = {2003},
    month = {05},
    isbn = {9780198506263},
    doi = {10.1093/acprof:oso/9780198506263.001.0001}
}

@article{MolloyReed1995,
  author  = {Molloy, Michael and Reed, Bruce},
  title   = "{A critical point for random graphs with a given degree sequence}",
  journal = {Random Structures and Algorithms},
  volume  = {6},
  number  = {2-3},
  pages   = {161--180},
  year    = {1995},
  doi     = {10.1002/rsa.3240060204},
}

@book{Robertson1988,
  author    = {Robertson, Tim and Wright, F. T. and Dykstra, Richard L.},
  title     = "{Order Restricted Statistical Inference}",
  publisher = {Wiley},
  address   = {Chichester},
  year      = {1988},
}

@article{Grimaldi2026,
doi = {10.3847/1538-3881/ae394b},
year = {2026},
month = {feb},
publisher = {The American Astronomical Society},
volume = {171},
number = {3},
pages = {154},
author = {Grimaldi, Claudio},
title = "{Undetected Past Contacts with Technological Species: Implications for Technosignature Science}",
journal = {The Astronomical Journal}
}

@incollection{Prantzos2008,
author="Prantzos, Nikos",
editor="Botta, Oliver
and Bada, Jeffrey L.
and Gomez-Elvira, Javier
and Javaux, Emmanuelle
and Selsis, Franck
and Summons, Roger",
title="{On the ``Galactic Habitable Zone''}",
bookTitle="Strategies of Life Detection",
year="2008",
publisher="Springer US",
address="Boston, MA",
pages="313--322",
isbn="978-0-387-77516-6",
doi="10.1007/978-0-387-77516-6_22",
}

@article{Gowanlock2011,
author = {M. G. Gowanlock and D. R. Patton and S. M. McConnell},
title ="{A Model of Habitability Within the Milky Way Galaxy}",
journal = {Astrobiology},
volume = {11},
number = {9},
pages = {855-873},
year = {2011},
doi = {10.1089/ast.2010.0555}
}

@article{Lineweaver2004,
author = {Charles H. Lineweaver  and Yeshe Fenner  and Brad K. Gibson },
title = "{The Galactic Habitable Zone and the Age Distribution of Complex Life in the Milky Way}",
journal = {Science},
volume = {303},
number = {5654},
pages = {59-62},
year = {2004},
doi = {10.1126/science.1092322}}

@article{Vukotic2016,
    author = {Vukoti\'{c}, B. and Steinhauser, D. and Martinez-Aviles, G. and \'{C}irkovi\'{c}, M. M. and Micic, M. and Schindler, S.},
    title = "{‘Grandeur in this view of life’: N-body simulation models of the Galactic habitable zone}",
    journal = {Monthly Notices of the Royal Astronomical Society},
    volume = {459},
    number = {4},
    pages = {3512-3524},
    year = {2016},
    month = {07},
    issn = {0035-8711},
    doi = {10.1093/mnras/stw829},
}

@article{Wang2013,
  title = "{Bond and site percolation in three dimensions}",
  author = {Wang, Junfeng and Zhou, Zongzheng and Zhang, Wei and Garoni, Timothy M. and Deng, Youjin},
  journal = {Physical Review E},
  volume = {87},
  issue = {5},
  pages = {052107},
  numpages = {8},
  year = {2013},
  month = {May},
  publisher = {American Physical Society},
  doi = {10.1103/PhysRevE.87.052107},
}

@article{NewmanZiff2000,
  title = "{Efficient Monte Carlo Algorithm and High-Precision Results for Percolation}",
  author = {Newman, M. E. J. and Ziff, R. M.},
  journal = {Physical Review Letters},
  volume = {85},
  issue = {19},
  pages = {4104--4107},
  numpages = {0},
  year = {2000},
  month = {Nov},
  publisher = {American Physical Society},
  doi = {10.1103/PhysRevLett.85.4104},
}

@article{GarlaschelliLoffredo2004,
  title = "{Patterns of Link Reciprocity in Directed Networks}",
  author = {Garlaschelli, Diego and Loffredo, Maria I.},
  journal = {Physical Review Letters},
  volume = {93},
  issue = {26},
  pages = {268701},
  numpages = {4},
  year = {2004},
  month = {Dec},
  publisher = {American Physical Society},
  doi = {10.1103/PhysRevLett.93.268701},
}

@article{Gonzalez2001,
title = "{The Galactic Habitable Zone: Galactic Chemical Evolution}",
journal = {Icarus},
volume = {152},
number = {1},
pages = {185-200},
year = {2001},
issn = {0019-1035},
doi = {10.1006/icar.2001.6617},
author = {Guillermo Gonzalez and Donald Brownlee and Peter Ward},
}

@article{HolmeSaramaki2012,
title = "{Temporal networks}",
journal = {Physics Reports},
volume = {519},
number = {3},
pages = {97-125},
year = {2012},
issn = {0370-1573},
doi = {10.1016/j.physrep.2012.03.001},
author = {Petter Holme and Jari Saram\"{a}ki}
}

@article{BlandHawthornGerhard2016,
   author = {Bland-Hawthorn, Joss and Gerhard, Ortwin},
   title = "{The Galaxy in Context: Structural, Kinematic, and Integrated Properties}", 
   journal= "Annual Review of Astronomy and Astrophysics",
   year = {2016},
   volume = {54},
   pages = {529-596},
   doi = {10.1146/annurev-astro-081915-023441},
   publisher = {Annual Reviews},
   issn = {1545-4282},
   type = {Journal Article}
}

@article{Luck2011,
doi = {10.1088/0004-6256/142/4/136},
year = {2011},
month = {sep},
publisher = {The American Astronomical Society},
volume = {142},
number = {4},
pages = {136},
author = {Luck, R. Earle and Lambert, David L.},
title = "{The Distribution of the Elements in the Galactic Disk. III. A Reconsideration of Cepheids from l = $30^\circ$ to $250^\circ$}",
journal = {The Astronomical Journal}
}

@article{Genovali2014,
	author = {{Genovali, K.} and {Lemasle, B.} and {Bono, G.} and {Romaniello, M.} and {Fabrizio, M.} and {Ferraro, I.} and {Iannicola, G.} and {Laney, C. D.} and {Nonino, M.} and {Bergemann, M.} and {Buonanno, R.} and {Fran\c{c}ois, P.} and {Inno, L.} and {Kudritzki, R.-P.} and {Matsunaga, N.} and {Pedicelli, S.} and {Primas, F.} and {Th\'{e}venin, F.}},
	title = "{On the fine structure of the Cepheid metallicity gradient in the Galactic thin disk}",
	DOI= "10.1051/0004-6361/201323198",
	journal = {Astronomy \& Astrophysics},
	year = 2014,
	volume = 566,
	pages = "A37",
}

@article{Chiappini1997,
doi = {10.1086/303726},
year = {1997},
month = {mar},
publisher = {},
volume = {477},
number = {2},
pages = {765},
author = {Chiappini, C. and Matteucci, F. and Gratton, R.},
title = "{The Chemical Evolution of the Galaxy: The Two-Infall Model}",
journal = {The Astrophysical Journal}
}

@article{GravityCollaboration2019,
author = {{GRAVITY Collaboration}},
title = "{A geometric distance measurement to the Galactic center black hole with 0.3\% uncertainty}",
	DOI= "10.1051/0004-6361/201935656",
	journal = {Astronomy \& Astrophysics},
	year = 2019,
	volume = 625,
	pages = "L10",
}

@incollection{Panov2017,
  author    = {Panov, Alexander D.},
  title     = {Dynamical generalizations of the {D}rake equation: the linear and non-linear theories},
  booktitle = {History \& Mathematics: Economy, Demography, Culture, and Cosmic Civilizations},
  editor    = {Grinin, Leonid E. and Korotayev, Andrey V.},
  publisher = {Uchitel Publishing House},
  address   = {Volgograd},
  year      = {2017},
  pages     = {218--228},
  isbn      = {978-5-7057-5247-8},
  url       = {https://arxiv.org/abs/1805.09058},
}

\end{document}